\documentclass[aps,twocolumn,preprintnumbers,amsmath,amssymb,nofootinbib,superscriptaddress,notitlepage]{revtex4-1}

\usepackage{graphicx,color}
\usepackage{relsize}
\usepackage{slashed}
\usepackage[normalem]{ulem}
\usepackage{tabu}
\usepackage{rotating}
\usepackage{bigstrut}
\usepackage{makecell}
\usepackage[dvipsnames]{xcolor}

\usepackage{amsmath}
\usepackage{amssymb,bm}
\usepackage{amsthm}
\usepackage{mathrsfs}
\usepackage{fancyhdr}
\usepackage{array}
\usepackage[all]{xy}
\usepackage{eufrak}
\usepackage{euscript}
\usepackage{enumerate}
\usepackage{slashed}
\usepackage{hyperref}
\usepackage{subfigure} 
\usepackage{mathtools}

\usepackage{soul}

\hypersetup{pdftex,colorlinks=true,linkcolor=blue,citecolor=blue,menucolor=black,urlcolor=blue,filecolor=blue}

\newcommand{\swu}{\affiliation{School of Physical Science and Technology,
	Southwest University, Chongqing 400715, China}}

 \newcommand{\tum}{\affiliation{TUM School of Natural Sciences, Physics Department, Technical University of Munich, Garching 85748, Germany}}

  \newcommand{\imp}{\affiliation{State Key Laboratory of Heavy Ion Science and Technology, Institute of Modern Physics, Chinese Academy of Sciences, Lanzhou 730000, China}}
  \newcommand{\nstucas}{\affiliation{School of Nuclear Sciences and Technology, University of Chinese Academy of Sciences, Beijing 101408, China}}
  \newcommand{\scnt}{\affiliation{Southern Center for Nuclear-Science Theory (SCNT), Institute of Modern Physics, Chinese Academy of Sciences, Huizhou 516000, China}}

\begin{document}

\title{The $S$-wave $\rho \pi$ dip in three-pion photoproduction and its possible connection to the \(a_1(1420)\) state}

\author{Mao-Jun Yan}~\email{yanmj0789@swu.edu.cn}
\swu

\author{Fang-Zheng Peng}~\email{fz.peng@tum.de}
\tum

\author{Chun-Sheng An}~\email{ancs@swu.edu.cn}
\swu

\author{Cheng-Rong Deng}~
\swu

\author{Ju-Jun Xie}~\email{xiejujun@impcas.ac.cn}
\imp
\nstucas
\scnt

\date{\today}

\begin{abstract}

We investigate a dip near $1.38 \,\mathrm{GeV}$ in the $J^{PC}=1^{++}$ $\rho \pi$ $S$-wave intensity extracted by CLAS Collaboration from $\gamma p \to \pi^+\pi^+\pi^-n$ reaction and its possible connection to the $a_1(1420)$ state. We compare three descriptions of the line shape: a coherent sum of two Breit--Wigner amplitudes, a Breit--Wigner amplitude combined with $K^\ast\bar K$ rescattering, and a coupled-channel treatment of $\rho\pi$ and $K^\ast\bar K$. In the coupled-channel fit, the elastic $\rho\pi$ scattering exhibits a minimum below the $K^\ast\bar K$ threshold, while the $K^\ast\bar K\to\rho\pi$ transition peaks around the same energy region. The two production contributions become comparable in magnitude there, making the dip sensitive to their relative phase. Both rescattering descriptions favor a stronger subtracted $K^\ast \bar K$ loop subtraction than obtained from threshold matching, indicating appreciable model dependence in the near-threshold dynamics. The present $40\,\mathrm{MeV}$ mass binning further limits the determination of the dip depth and width. In addition, it is found that the CLAS dip offers a complementary experimental probe of the $K^\ast \bar K$ dynamics proposed for the $a_1(1420)$ enhancement in the $f_0(980) \pi$ channel.
\end{abstract}

\maketitle

\section{Introduction}

The nature of the low-lying axial-vector mesons remains an important question in light-hadron spectroscopy~\cite{ParticleDataGroup:2026mpi}. Their masses, widths, decay properties, and production mechanisms provide valuable information on nonperturbative QCD and the role of hadronic interactions in the formation of excited hadrons~\cite{Guo:2017jvc}. Various interpretations of these states have been proposed, including conventional quark-antiquark configurations~\cite{Cheng:2011pb,Chen:2015iqa}, dynamically generated resonances from vector-pseudoscalar ($VP$) interactions~\cite{Roca:2005nm,Geng:2006yb,PhysRevD.106.114015}, and tetraquark configurations~\cite{Wang:2014bua,Chen:2015fwa,Gutsche:2017twh,Sundu:2017xct,Wu:2025mae}. In particular, the attractive interaction between vector and pseudoscalar mesons provides a natural framework for investigating the dynamical origin of axial-vector resonances within the chiral unitary approach~\cite{Roca:2005nm,Roca:2012rx,Zhang:2016bmy,Zhang:2018kdz}.

A pronounced enhancement accompanied by rapid phase motion was observed by the COMPASS Collaboration in the $J^{PC}=1^{++}$ $f_0(980) \pi$ $P$-wave in diffractive three-pion production~\cite{COMPASS:2018uzl}. A resonance-model analysis yielded a state with mass of approximately $1.41\,\mathrm{GeV}$ and a width of about $160\,\mathrm{MeV}$~\cite{COMPASS:2018uzl}, which is the resonancelike $a_1(1420)$. The proximity of this structure to the $K^\ast\bar K$ threshold has stimulated considerable interest in the role of hadronic rescattering and kinematic singularities in its formation. The observation of the $a_1(1420)$ state~\cite{COMPASS:2015kdx,COMPASS:2018uzl} has introduced an additional challenge to our understanding of the isovector axial-vector meson spectrum. 

The $a_1(1420)$ illustrates a broader problem in exotic hadron spectroscopy~\cite{ParticleDataGroup:2026mpi,COMPASS:2020yhb,Sakthivasan:2026emy}. Many exotic hadron candidates have been observed near two-hadron thresholds, where kinematic singularities and nonperturbative final-state interactions can simultaneously influence the measured line shapes~\cite{Guo:2017jvc,Guo:2019twa}. In particular, the kinematic conditions favorable for a triangle singularity (TS) can place a pair of intermediate hadrons close to their threshold, where their mutual interaction may become important. The interplay between these mechanisms complicates the identification of nearby scattering poles from resonance-like enhancements, as discussed, for example, in studies of the $X(3872)$ \cite{Guo:2019qcn,He:2021ihy,Yan:2022eiy}, $Z_c(3900)$ \cite{Pilloni:2016obd,Yang:2020nrt,Guo:2020vmu,Chen:2023iee,Chen:2023def,Yu:2024sqv,Liu:2024nac,Liu:2024ziu,Chen:2026fnz,Shi:2026hwn}, and $W_{c1}$ \cite{Tan:2026xdw}~\footnote{The notation $W_{c1}$ is used in Refs.~\cite{Peng:2023lfw,Zhang:2024fxy,Ji:2025hjw, Nakamura:2026xax,Germani:2026yhe,Dong:2026qbr,Shi:2026hwn,Wang:2026wai} to denote a predicted near-threshold C-parity partner of the $Z_c(3900)$, associated with the $D\bar D^{\ast}$ interaction.}. These examples motivate testing a proposed scattering interaction in reactions with different production and transition mechanisms.

A particularly appealing explanation of the resonancelike $a_1(1420)$ involves a triangle singularity associated with the $K^\ast K \bar K$ intermediate state~\cite{Mikhasenko:2015oxp,Aceti:2016yeb,COMPASS:2020yhb}. In this mechanism, the decay of the $K^\ast$ into $K\pi$, followed by the rescattering of the $K\bar K$ pair into the $f_0(980)$, produces a localized enhancement in the $f_0(980)\pi$ invariant mass distribution~\cite{Mikhasenko:2015oxp,Aceti:2016yeb}~\footnote{Note that the possible connection of the $a_1(1420)$ to a triangle singularity was first pointed out by Qiang Zhao at the HADRON 2013 Conference in Nara, where the COMPASS result was first reported~\cite{Guo:2019twa}.}. A subsequent analysis by the COMPASS Collaboration demonstrated that the triangle mechanism can reproduce
both the observed enhancement and its phase motion \cite{COMPASS:2020yhb}. The sensitivity of triangle singularities to the masses and widths of the intermediate particles makes them particularly relevant to the interpretation of near-threshold hadronic structures~\cite{Guo:2019twa}.

Complementary observables have also been used to constrain near-threshold interactions in the light-hadron sector. In antikaon--nucleon scattering, information from related meson--baryon channels provides cross-channel constraints on the subthreshold amplitude~\cite{Lu:2022hwm}. In the baryon sector, structures near the $\bar K N$ threshold have been studied through invariant-mass
distributions in several production reactions~\cite{Lyu:2024qgc,Li:2025exm,Lyu:2026ums,Lyu:2026ack,Zhang:2026igc}, and through femtoscopic correlations~\cite{Li:2024tvo}, as part of the broader search for low-lying excited $\Sigma^\ast$ states~\cite{Wang:2024jyk}. In the meson sector, coupled-channel calculations have explored a possible dynamical interpretation of the $\pi_1(1600)$ with a substantial $K_1(1270)\bar K$ component~\cite{Yan:2023vbh}. These studies motivate examining the isovector $K^\ast\bar K$ interaction through its effects in both the $f_0(980)\pi$ and $\rho\pi$ final states. For the $a_1(1420)$ state, the intermediate pair of interest is the isovector $K^\ast\bar K$ system. In our previous study~\cite{Yan:2025bez}, we investigated the interplay between the TS mechanism and the nonperturbative $K^\ast\bar K$ interaction in the isovector axial-vector channel. We found that pole-enhanced $K^\ast\bar K$ rescattering can substantially modify the line shape generated by the triangle mechanism and provide a qualitative description of the $a_1(1420)$ enhancement. An independent probe of the same $K^\ast\bar K$ interaction in a different final state would therefore be particularly valuable for testing its dynamical role in the formation of the $a_1(1420)$.

An interesting opportunity is provided by the three-pion photoproduction reaction $\gamma p\to \pi^+ \pi^+ \pi^-n$ measured by the CLAS Collaboration~\cite{CLAS:2008zko}. The extracted $1^{++}$ $\rho\pi$ $S$-wave intensity exhibits a broad enhancement associated with the
$a_1(1260)$ state, followed by a pronounced dip near $1.38\,\mathrm{GeV}$ and a subsequent recovery of the intensity. A previous theoretical study of this reaction considered the contribution of the $a_1(1260)$ state~\cite{Zhang:2018kdz}. The rapid decrease and recovery of the intensity in the vicinity of the $K^\ast\bar K$ threshold are difficult to accommodate with a single broad Breit--Wigner
amplitude~\cite{Zhang:2018kdz}. Of particular interest is that the $\rho\pi$ $S$-wave and the $f_0(980)\pi$ $P$-wave carry the same quantum numbers, $I^G(J^{PC})=1^-(1^{++})$, and both exhibit pronounced structures near the nominal $K^\ast\bar K$ threshold. The two channels probe different aspects of the underlying dynamics. While the $f_0(980)\pi$ channel provides favorable kinematics for the $K^\ast K\bar K$ triangle singularity, the $\rho\pi$ channel contains a sizable contribution from the broad $a_1(1260)$ with which the $K^\ast\bar K$ rescattering amplitude can interfere. This raises the question of whether the same near-threshold $K^\ast\bar K$ dynamics can manifest itself as an enhancement in the $f_0(980)\pi$ channel and a suppression in the $\rho\pi$ channel.

The appearance of peaks and dips in different hadronic channels is a characteristic feature of coupled-channel dynamics. Examples have been
discussed in connection with the $\pi\pi$--$K\bar K$ system~\cite{Dai:2014ala} and the $D_s\bar D_s$--$J/\psi\phi$ system~\cite{Yan:2026zvw}. In a coupled-channel framework, different scattering amplitudes share a pole structure, while their numerator functions and the interference between different production mechanisms can lead to substantially different line shapes. Consequently, a nearby pole may manifest itself through an enhancement in one channel and a dip in another. In the present case,
the leading-order Weinberg--Tomozawa (WT) interaction is attractive in both the $\rho\pi$ and $K^\ast\bar K$ channels \cite{Roca:2005nm}, providing a dynamical basis for investigating such a possibility. Several features of the present system complicate the interpretation of the dip. The physical width of the $K^\ast$, $\Gamma_{K^\ast} \simeq 50\,\mathrm{MeV}$, is comparable to the energy scale over which the
$\rho\pi$ intensity changes rapidly. The $K^\ast\to K\pi$ decay introduces a three-body $K\bar K\pi$ cut and modifies the analytic structure of the amplitude near the nominal $K^\ast\bar K$ threshold. The treatment of the unstable constituent can therefore affect the near-threshold pole structure. Furthermore, the CLAS intensity is reported in mass bins of $40\,\mathrm{MeV}$, which limits the determination of the position, depth, and width of a localized suppression. The change of the partial-wave set at $1.36\,\mathrm{GeV}$ in the original CLAS analysis~\cite{CLAS:2008zko} also motivates a future reassessment of the stability of the dip using a  partial-wave basis across this region.

In this work, we investigate the possible dynamical origin of the dip in the $\rho\pi$ invariant-mass distribution and its connection to the $a_1(1420)$ state. Three descriptions are considered. First, we employ a coherent sum of two Breit--Wigner amplitudes to characterize the energy scales associated with the broad enhancement and the dip. Second, we replace the higher-mass Breit--Wigner component with a $K^\ast\bar K$ rescattering amplitude to examine whether the near-threshold interaction can provide the required rapid energy dependence. Finally, we investigate the $\rho\pi$--$K^\ast\bar K$ system within a coupled-channel framework and analyze how the elastic and transition amplitudes contribute to the observed spectrum. Particular attention is paid to the interference mechanism, the sensitivity of the dip to the treatment of the $K^\ast\bar K$ threshold, and the strength of the interaction required to describe the data. Our aim is to assess whether the CLAS dip can provide an independent experimental constraint on the near-threshold dynamics potentially associated
with the $a_1(1420)$ state.

This article is organized as follows. In Sec.~\ref{sec:II}, we present the two phenomenological descriptions of the $\rho\pi$ invariant-mass spectrum and compare their fits to the CLAS data. In Sec.~\ref{sec:III}, we develop the $\rho\pi$--$K^\ast\bar K$ coupled-channel model, analyze how interference shapes the dip, and examine its sensitivity to the treatment of the $K^\ast\bar K$ threshold. We then discuss the possible connection between the CLAS dip and the $a_1(1420)$ enhancement observed by the COMPASS Collaboration. Finally, a short summary is given in Sec.~\ref{sec:IV}.

\section{Phenomenological descriptions of the $\rho\pi$ invariant-mass spectrum}\label{sec:II}

\subsection{Two resonances in the Breit-Wigner formulae}

\begin{figure}[htbp]
	\centering
\includegraphics[scale=0.5]{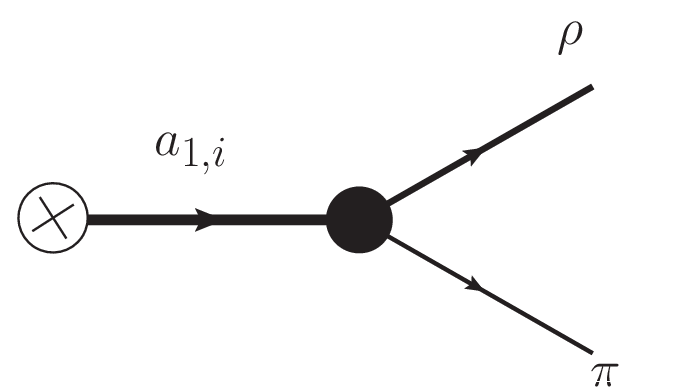}
\caption{Schematic diagram of the two Breit--Wigner contributions to $\rho \pi$ production in $\gamma p\to 3\pi n$. The crossed circle denotes the effective production vertex for the axial-vector component $a_{1,i}$ ($i=1,2$), and the filled circle denotes its $S$-wave decay into $\rho\pi$.  }\label{Fig:product1}
\end{figure}

Following the studies of Refs.~\cite{Frabetti:2003pw,Rosner:2006vc,Baru:2024ptl}, a dynamic is introduced to the photon-production of $a_1$ and its decay process, and represented by the Feynman diagram in Fig.~\ref{Fig:product1}, where the production is factored out by the circle cross vertex whose strength is parameterized by a constant $V_{p, i}$. Assuming the final state interaction between $\rho \pi$ and the neutron is negligible. Then, the amplitude of the transition in $\rho\pi$ invariant mass distribution is 
\begin{equation}
    \mathcal{M}_1=\frac{V_{p,1}g_1}{w-m_1+i\frac{\Gamma_1}{2}}+\frac{V_{p,2}g_2 e^{i\,\theta}}{w-m_{2}+i\frac{\Gamma_{2}}{2}}, \label{eq:2BW}
\end{equation}
with the total energy $w$ of $\rho\pi$ in the center of mass frame, where the $m_{1,2}$ and $\Gamma_{1,2}$ are the parameters of the two axial-vector mesons. $g_1$ and $g_2$ are the couplings of the two resonances to $\rho\pi$ in S-wave, respectively, where $\theta$ is the relative phase between the two states. The observed final state is $\pi\pi\pi $, with $w=M_{3\pi}$ the invariant mass of the final state $\pi \pi \pi$ and $\sqrt{s_{\pi\pi}} = M_{\pi\pi}$ the invariant mass for the pion pair assigned to the $\rho$. We work in the quasi-two-body approximation and take the reduced $S$-wave amplitude $\mathcal{M}_1(w)$ in Eq.~\eqref{eq:2BW} to be independent of $s_{\pi\pi}$. We retain a single $\rho$ pairing and neglect interference between alternative pion pairings.

In the isospin limit, we use the relativistic Breit--Wigner spectral function
\begin{equation*}
  \begin{aligned}
  \mathcal{A}_{\rho}(s_{\pi\pi})  &= -\frac{1}{\pi}\operatorname{Im}
    \frac{1}{s_{\pi\pi}-m_{\rho}^{2}
             +i\sqrt{s_{\pi\pi}}\,\Gamma_{\rho}(s_{\pi\pi})} \\
  &= \frac{1}{\pi}
    \frac{\sqrt{s_{\pi\pi}}\,\Gamma_{\rho}(s_{\pi\pi})}
         {(s_{\pi\pi}-m_{\rho}^{2})^{2}
           +s_{\pi\pi}\,\Gamma_{\rho}^{2}(s_{\pi\pi})}.
  \end{aligned}
\end{equation*}
Considering only the $\rho \to \pi\pi$ decay and neglecting other $\rho$ decay modes, the energy dependent width is written as
\begin{eqnarray}
  \Gamma_{\rho}(s_{\pi\pi}) &=&  \displaystyle \Gamma_{\rho}^{0}    \frac{m_{\rho}}{\sqrt{s_{\pi\pi}}}
    \left[\frac{k_{\pi}(s_{\pi\pi})}{k_{\pi}(m_{\rho}^{2})}\right]^{3}, \nonumber \\
  k_{\pi}(s_{\pi\pi}) &=& \tfrac{1}{2}\sqrt{s_{\pi\pi}-4m_{\pi}^{2}}, \nonumber
\end{eqnarray}
where $\Gamma_{\rho}^{0} = \Gamma_{\rho}(m_{\rho}^{2}) = 150$ MeV denotes the $\rho$ width~\cite{ParticleDataGroup:2026mpi}. The cubic momentum dependence follows from the $P$-wave decay $\rho\to\pi\pi$. This decay phase space is already included in $\mathcal{A}_{\rho}$.

We fit the reconstructed $\rho\pi$ invariant-mass spectrum, with $w=M_{\rho\pi}=M_{3\pi}$ for the selected $\pi\pi$ pair and the bachelor pion. The $\pi\pi$ invariant mass is restricted to $M_{\pi \pi } \leq m_\rho+2\Gamma_\rho^0$. The line shape used in the fit is
\begin{equation}
  \frac{dN}{dw}
  = \mathcal{N}\,|\mathcal{M}_1(w)|^2 \int_{2m_\pi}^{m_{\rho}+2\Gamma_{\rho}} dM_{\pi \pi } \mathcal{A}_\rho(s_{\pi\pi})\,
    q_{\rho\pi}(w,s_{\pi\pi}),
  \label{eq:rho_folded_3pi_spectrum}
\end{equation}
where
\begin{equation*}
  \begin{aligned}
    q_{\rho\pi}(w,s_{\pi\pi})
    &= \frac{\lambda^{1/2}(w^2,s_{\pi\pi},m_\pi^2)}{2w},
  \end{aligned}
\end{equation*}
with $\lambda(x,y,z)=(x-y-z)^2-4yz$. The overall factor $\mathcal{N}$ is absorbed into the $V_{p,1}g_1$ and $V_{p,2}g_2$.

\begin{figure}[htbp]
	\centering
\includegraphics[scale=0.6]{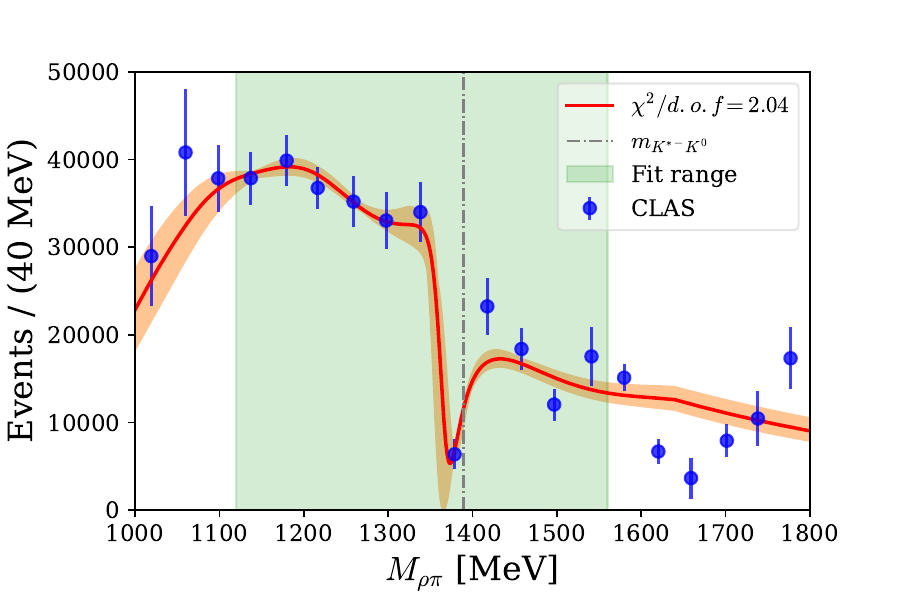}
	\caption{Fitting to the observation of the $\rho\pi$ invariant mass distribution with two resonances in the Breit-Wigner formula. The vertical dashed-dotted line stands for the $K^{\ast}\bar{K}$ mass threshold.} \label{Fig:fit1}
\end{figure}

The CLAS $J^{PC} = 1^{++}$ $\rho\pi$ $S$-wave intensity shows a broad low-mass enhancement followed by a sharp decrease and recovery near $1.38\,\mathrm{GeV}$~\cite{CLAS:2008zko}. A single broad Breit--Wigner amplitude has difficulty describing both features. We therefore adopt the coherent sum of two Breit--Wigner amplitudes in Eq.~\eqref{eq:2BW} as a phenomenological reference. The seven-parameter $\chi^2$-fit over $M_{\rho \pi} \sim 1120$--$1560\,\mathrm{MeV}$ yields $\chi^2/\mathrm{d.o.f.}=2.04$. The fitted curve and model parameters are shown in Fig.~\ref{Fig:fit1} and Table~\ref{tab:table1}, respectively. On can see that the fitted numerical results describe the broad enhancement, with some tension in two bins within the fit interval. Around $M_{\rho \pi} = 1.60\,\mathrm{GeV}$, the extrapolated curve shows larger deviations, in a region where higher axial-vector contributions such as the $a_1(1640)$ may become relevant~\cite{ParticleDataGroup:2026mpi}.

\begin{table}[htbp]
\caption{The fit parameters in Eq.~(\ref{eq:2BW}).}
\label{tab:table1}
\renewcommand{\arraystretch}{1.2}
\begin{tabular}{|c|c|c|}
\hline\hline
$V_{p,1}g_1$ [$\times 10^6$] & $m_1 [\rm MeV]$ & $\Gamma_1 [\rm MeV]$ \\
\hline
$-0.61 \pm 0.10$ & $1060\pm 60$ & $530\pm60$ \\
\hline
$V_{p,2}g_2$ [$\times 10^4$]; $\theta$ [rad] & $m_2 [\rm MeV]$ & $\Gamma_2 [\rm MeV]$ \\
\hline
$1.45 \pm 0.56$; $0.22 \pm 0.23$ & $1366 \pm 10$ & $30.0 \pm 5.5$ \\
\hline\hline
\end{tabular}
\end{table}

The lower-mass component is associated with the broad $a_1(1260)$ contribution. Its fitted mass and width are $(1060\pm60)\,\mathrm{MeV}$ and $(530\pm60)\,\mathrm{MeV}$, respectively. The central value of the mass lies $60\,\mathrm{MeV}$ below the lower edge of the fit interval, so the fitted bins sample mainly the high-mass side of this Breit--Wigner term. The spectral function for the $\rho$ meson and the energy dependence of the $\rho \pi$ phase space can also shift the maximum of the mass distribution relative to the Breit--Wigner mass parameter. The extracted parameters thus characterize the broad component within the present parametrization and fit interval. 

The higher-mass component has a fitted mass of $(1366 \pm 10)\,\mathrm{MeV}$ and a width of $(30.0 \pm 5.5)\,\mathrm{MeV}$. The two fitted widths exhibit a pronounced hierarchy, with $\Gamma_2/\Gamma_1\simeq0.057$. In the vicinity of the dip, the broad $a_1(1260)$ contribution varies slowly in both magnitude and phase, whereas the higher-mass component undergoes a rapid phase variation over a much
narrower mass interval. The fitted phase $\theta=0.22\pm0.23$ is compatible with zero within one standard deviation. Together with the opposite signs of $V_{p,1}g_1$ and $V_{p,2}g_2$, this result is consistent with a relative phase of $\pi$ between the numerator coefficients. The energy dependence of the relative phase between the two amplitudes is governed by their Breit--Wigner propagators, allowing the interference pattern to vary rapidly in the vicinity of the dip.

Another characteristic feature of the CLAS spectrum is the asymmetry across the dip around $M_{\rho \pi} = 1.38$ GeV. The lineshape decreases sharply over a single mass bin and subsequently recovers to a level substantially below that on the low-mass side. Such an asymmetric lineshape can arise from the interference of a rapidly varying amplitude. The interference term can change sign across the narrow structure, modifying the lineshape differently on its two sides and shifting the position of the minimum relative to the Breit--Wigner mass. The width of the dip therefore depends on the relative strengths and phases of the two contributions. Furthermore, the fitted
width of the higher-mass component is smaller than the experimental mass-bin width of $40\,\mathrm{MeV}$, making its extraction sensitive to the assumed functional form of the amplitude and the treatment of bin integration. The extracted width should thus be interpreted within the present parametrization.

The fitted mass of the higher-mass component lies approximately $20\,\mathrm{MeV}$ below the nominal $K^\ast\bar K$ threshold. Its separation from the threshold is comparable to its fitted width, and both energy scales are smaller than the physical width of the $K^\ast$, $\Gamma_{K^\ast}\simeq50\,\mathrm{MeV}$. The proximity of these scales suggests that the rapid energy dependence associated with $K^\ast\bar K$ rescattering and the finite width of the $K^\ast$ may play an important role in shaping the $\rho\pi$ invariant-mass distribution in this region.

The same $K^* \bar K$ intermediate channel enters the triangle mechanism studied by COMPASS for the $a_1(1420)$ state~\cite{COMPASS:2020yhb}. In that analysis, the transition to $f_0(980)\pi$ through a triangle singularity reproduced the enhancement and its rapid phase motion in the $f_0(980)\pi$ $P$-wave~\cite{COMPASS:2020yhb}. The COMPASS resonance-model analysis yielded a width of $161^{+11}_{-14}\,\mathrm{MeV}$~\cite{COMPASS:2018uzl}, compared with about $30\,\mathrm{MeV}$ for the higher-mass Breit--Wigner component in our fit. These values characterize different features of the respective parametrizations: the COMPASS enhancement and a narrow amplitude component introduced near the CLAS dip. The possible connection thus concerns the role of the $K^\ast\bar K$ intermediate channel in shaping both spectra. In the following, we test whether $K^\ast\bar K$ rescattering can provide the rapid energy dependence needed to describe the $\rho \pi$ dip in photoproduction.

\subsection{Interference between a Breit--Wigner amplitude and $K^\ast\bar K$ rescattering}

\begin{figure}[htb]
	\centering
\includegraphics[scale=0.30]{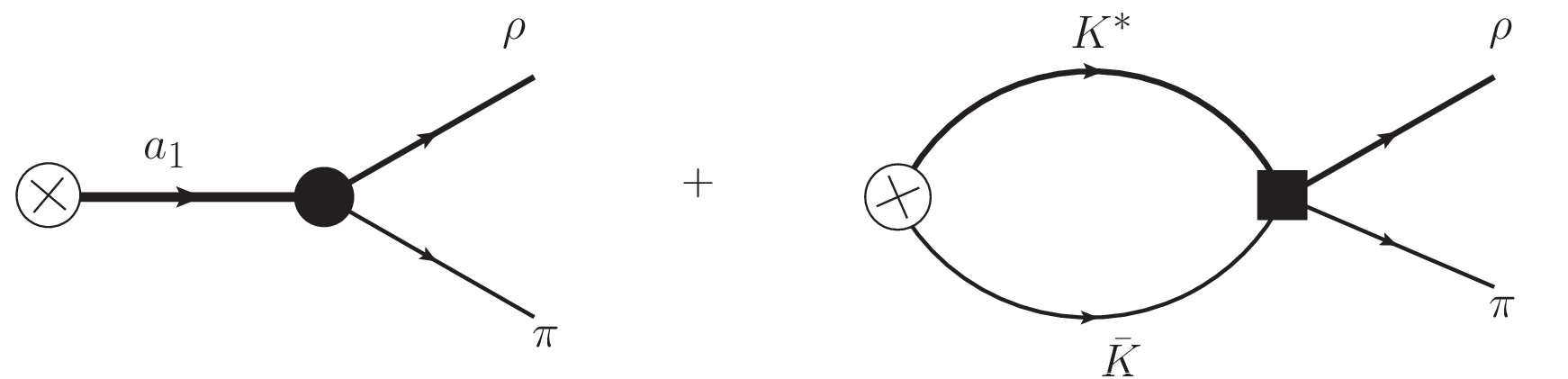}
	\caption{Schematic diagrams of the two contributions to $\rho\pi$ production in $\gamma p\to 3\pi n$. The crossed circles denote the effective production vertices. In the left diagram, the filled circle denotes the $S$-wave decay of the $a_1$ into $\rho\pi$.
In the right diagram, the filled square denotes the $K^\ast\bar K\to\rho\pi$ transition, treated to first order after resumming elastic $K^\ast\bar K$ scattering. The two contributions are added coherently.} \label{Fig:product2}
\end{figure}

To examine whether the dip can be reproduced through $K^\ast\bar K$ rescattering, we replace the higher-mass Breit--Wigner component of Eq.~\eqref{eq:2BW} by a rescattering amplitude. As illustrated in Fig.~\ref{Fig:product2}, elastic $K^\ast\bar K$ scattering is resummed, and the transition to $\rho\pi$ is included at leading order in the transition kernel. The two production mechanisms contribute coherently,
\begin{equation}
\mathcal{M}_2(w)
= \frac{g_a e^{i\phi}}{w-m_a + i \frac{\Gamma_a}{2}} + \frac{\lambda_{a2}} {1-V_{22}(w^2)\hat{G}_{K^\ast\bar K}(w^2)}\, . \label{eq:1BW}
\end{equation}
Here $g_a$, $m_a$, and $\Gamma_a$ are the effective production strength, mass, and width of the lower-mass Breit--Wigner component. The parameter $\phi$ is the relative phase of the two production coefficients in the convention where $\lambda_{a2}$ is real. We approximate the numerator of the rescattering term by the constant $\lambda_{a2}$ and retain the energy dependence of the elastic loop in its denominator.

We label the $\rho\pi$ and $K^\ast\bar K$ channels by $\ell=1$ and $2$, respectively. The elastic $K^\ast\bar K$ interaction is described by the leading-order Weinberg--Tomozawa kernel for vector--pseudoscalar scattering~\cite{Roca:2005nm},
\begin{equation}
\begin{aligned}
V_{22}(w^2)
&= \frac{-\epsilon\cdot\epsilon'}{8F_\pi^2}
   \biggl[3w^2-(M^2+m^2+M'^2+m'^2) \\
&\qquad - \frac{(M^2-m^2)(M'^2-m'^2)}{w^2}
   \biggr].
\end{aligned}
\label{Eq:wt}
\end{equation}
Here $F_\pi=92.1\,\mathrm{MeV}$. The masses $M$ and $m$ refer to the incoming $K^\ast$ and $\bar K$, and $M'$ and $m'$ to the outgoing particles. The four-vectors $\epsilon$ and $\epsilon'$ denote the polarizations of the incoming and outgoing vector mesons, respectively. Over the fitted mass interval, we approximate the scalar coefficient of the transition kernel by a constant, $V_{12}=V_{21}=c_{12}\,\epsilon\cdot\epsilon'$. In this first rescattering model we set $V_{11}=0$ and treat the transition as a perturbation about elastic $K^\ast\bar K$ scattering.

In the on-shell chiral unitary approach, the Bethe--Salpeter equation gives
\begin{equation}
T(s)=\bigl[1-V(s)\hat G(s)\bigr]^{-1}V(s),
\label{Eq:BS}
\end{equation}
where $\hat G$ is diagonal,
\begin{equation}
\hat G_{\ell \ell}(s) = G_\ell(s) \left(1+\frac{p_\ell^2(s)}{3M_\ell^2}\right),
\end{equation}
where $s=w^2$. The matrix equation is understood in terms of the partial-wave kernels after the external polarization structure has been factored out. At first order in the transition kernel, Eq.~\eqref{Eq:BS} gives 
\begin{equation}
T_{21}(s) = \frac{V_{21}(s)}{1-V_{22}(s)\hat G_{22}(s)} + \mathcal{O}(c_{12}^{3}),
\end{equation}
with $\vert c_{12}^2 \hat{G}_{11}(s) \hat{G}_{22}(s)/(1-V_{22}(s)\hat G_{22}(s) )\vert \ll 1 $. The denominator resums elastic $K^\ast\bar K$ rescattering. Feedback from the $\rho \pi$ channel enters the elastic amplitude at order $c_{12}^{2}$ and is included in the coupled-channel calculation below. The scalar loop function $G_\ell$ contains a pseudoscalar of mass $m_\ell$ and a vector meson of mass $M_\ell$. Within the dimensional regularization, it is written as
\begin{widetext}
\begin{align}
G_\ell(s) = \frac{1}{16\pi^2}\Bigg[
&\mathring a_\ell(\mu) +\ln\frac{M_\ell^2}{\mu^2} + \frac{m_\ell^2-M_\ell^2+s}{2s} \ln\frac{m_\ell^2}{M_\ell^2}
\nonumber \\
& +\frac{p_\ell}{\sqrt{s}}\left( \ln\frac{s-m_\ell^2+M_\ell^2+2p_\ell\sqrt{s}}
          {-s+m_\ell^2-M_\ell^2+2p_\ell\sqrt{s}}
+ \ln\frac{s+m_\ell^2-M_\ell^2+2p_\ell\sqrt{s}}
          {-s-m_\ell^2+M_\ell^2+2p_\ell\sqrt{s}}
\right)
\Bigg]. \label{eq:Gdr}
\end{align}
\end{widetext}
The subtraction constant $\mathring a_\ell(\mu)$ compensates for changes in the regularization scale $\mu$. We use $\mu=1\,\mathrm{GeV}$ in the fits. For the fitted line shapes, we incorporate the vector-meson widths in the loop functions through the complex-mass prescription $M_\ell=M_\ell^{\mathrm{phy}}-i\Gamma_\ell/2$. The total four-momentum is $P$, with $P^2=s$, and the on-shell relative momentum in the center-of-mass frame is
\begin{equation}
p_\ell(s)=
\frac{\sqrt{\bigl[s-(M_\ell+m_\ell)^2\bigr] \bigl[s-(M_\ell-m_\ell)^2\bigr]}}{2\sqrt{s}}. \label{Eq:pcm}
\end{equation}

\begin{figure}[htbp]
    \centering
    \includegraphics[scale=0.60]{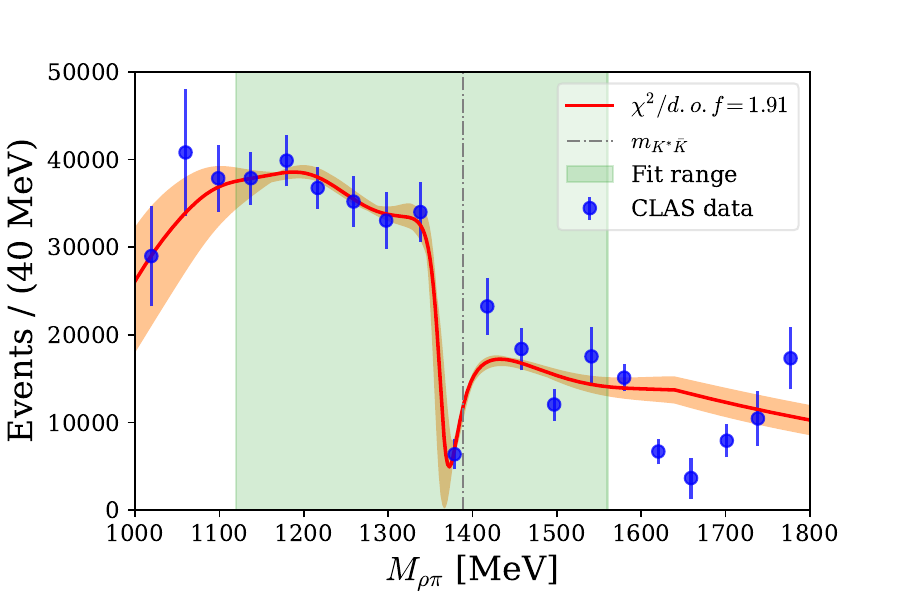}
    \caption{As in Fig.~\ref{Fig:fit1} but for the fit with the coherent sum of a Breit--Wigner amplitude and the $K^\ast\bar K$
    rescattering amplitude in Eq.~\eqref{eq:1BW}.}
    \label{Fig:fit2}
\end{figure}

As shown in Fig.~\ref{Fig:fit2}, the coherent sum of the Breit--Wigner amplitude and the $K^\ast \bar K$ rescattering amplitude captures both the broad enhancement at low masses and the pronounced dip just below the nominal $K^\ast\bar K$ threshold. The fit yields $\chi^2/\mathrm{d.o.f.}=1.91$, comparable to the value of $2.04$ obtained in the two-Breit--Wigner fit, despite having one fewer free parameter. Some discrepancies remain in the bins immediately above the dip, where the calculated intensity recovers more slowly than indicated by the data. The comparable fit quality of the two parametrizations suggests that the rapid energy dependence required in the vicinity of the dip can be accommodated by $K^\ast\bar K$ rescattering without introducing a second Breit--Wigner resonance.

The fitted parameters are listed in Table~\ref{tab:table2}. The mass and width of the lower-mass Breit--Wigner component are $(990\pm190)\,\mathrm{MeV}$ and $(650\pm90)\,\mathrm{MeV}$, respectively, consistent within uncertainties with those obtained in the
two-Breit--Wigner amplitude fit. The broad contribution associated with the $a_1(1260)$ state thus remains relatively stable against the replacement of the higher-mass Breit--Wigner component by the $K^\ast\bar K$ rescattering amplitude. The larger uncertainty in the extracted mass reflects the limited constraints on the low-mass side of this broad structure within the fit interval.

\begin{table}[htbp]
    \centering
    \caption{Fitted parameters of the Breit--Wigner plus $K^\ast\bar K$ rescattering amplitude in Eq.~\eqref{eq:1BW}.}  \label{tab:table2}
    \renewcommand{\arraystretch}{1.2}
    \begin{tabular}{|c|c|c|}
        \hline
        \hline
        $g_a$ & $m_a\,[\mathrm{MeV}]$
        & $\Gamma_a\,[\mathrm{MeV}]$ \\
        \hline
        $(0.77\pm0.26)\times10^6$
        & $990\pm190$ & $650\pm90$ \\
        \hline
        $\phi\,[\mathrm{rad}]$ & $\lambda_{a2}$
        & $a_2(\mu)$ \\
        \hline
        $5.07\pm0.39$ & $-1.76\pm0.46$ & $-3.09\pm0.15$ \\
        \hline
        \hline
    \end{tabular}
\end{table}

In the present parametrization, the energy dependence of the second contribution originates from the denominator of $(1-V_{22}\hat{G}_{K^\ast\bar K})$ in Eq.~\eqref{eq:1BW}. For an attractive interaction, the magnitude of this denominator can become small
near threshold, enhancing the rescattering amplitude and inducing a rapid variation of its phase. The fitted relative phase $\phi=(5.07\pm0.39)\,\mathrm{rad}$ sets the phase offset between the two production mechanisms, while their energy-dependent relative phase is determined by the Breit--Wigner propagator and the $K^\ast\bar K$ rescattering amplitude. Near the $K^\ast\bar K$ threshold, rescattering
can bring the $K^\ast\bar K\to\rho\pi$ contribution to a magnitude comparable to that of the broad Breit--Wigner amplitude.

In this fit, a relatively large negative subtraction constant, $a_2(\mu)=-3.09\pm0.15$ is obtained. At the subtraction scale
$\mu=1\,\mathrm{GeV}$, matching the loop functions at the $K^\ast\bar K$ threshold in the stable $K^\ast$ limit ($\Gamma_{K^*} = 0$) gives $\mathring a_2(\mu)=-1.28$ and $-1.63$ for cutoff regularization with $q_{\max}=0.8$ and $1.0\,\mathrm{GeV}$, respectively. The fitted subtraction constant is therefore substantially more negative than the values obtained from the threshold matching. With the WT interaction fixed, this difference enhances the effective attraction in the $K^\ast\bar K$ channel and has a direct consequence for the near-threshold pole structure. To illustrate the dynamical implications of the fitted subtraction constant, we consider the elastic $K^\ast\bar K$ amplitude in the stable $K^\ast$ limit. The WT interaction in the isovector $K^\ast\bar K$ channel is attractive but relatively weak, with $C_{22}=-1$. A pole reaches the threshold on the second Riemann sheet of $K^{\ast} \bar{K}$ when
\begin{equation}
    1-V_{22}(s_{\rm th}) G_{K^\ast\bar K}[s_{\rm th};a(\mu)_{\rm crit}] = 0,  \label{eq:critical_au}
\end{equation}
where $s_{\rm th}=(m_{K^\ast} +m_K)^2$. For the WT interaction adopted here, this condition yields $a(\mu)_{\rm crit}\simeq-2.4$ at $\mu=1\,\mathrm{GeV}$. The subtraction constants obtained from threshold matching is different with this critical value, indicating that the WT interaction alone is insufficient to generate a bound state within the corresponding range of cutoff parameters. While the fitted subtraction constant, $a_2(\mu)=-3.09\pm0.15$, is also different with the critical value, effectively compensating for the relatively weak attraction in the isovector $K^\ast\bar K$ channel. This sensitivity to the subtraction constant indicates that the near-threshold pole structure depends on the treatment of short-distance dynamics. In the present calculations, the relatively large negative subtraction constant may absorb contributions from higher-order interactions and the neglected energy dependence of the production and transition vertices. The fit thus suggests a possible role of enhanced $K^\ast \bar K$ rescattering in shaping the dip, while the existence of an isovector $K^\ast\bar K$ quasibound state remains an open question.

It is worthy to mention that the coupling to the open $\rho\pi$ channel may modify both the position and the width of the dynamically generated pole. To examine how these effects influence the dip, we next consider the $\rho\pi$ and $K^\ast\bar K$ channels within a coupled-channel framework.

\section{The $\rho\pi$ and $K^\ast\bar K$ coupled-channel scattering}\label{sec:III}

In the previous parametrization, the broad low-mass enhancement was described by an explicit Breit--Wigner amplitude, while the transition from $K^\ast\bar K$ to $\rho \pi$ was treated perturbatively. We now investigate whether the coupled-channel dynamics can simultaneously account for the broad enhancement and the near-threshold dip without introducing explicit axial-vector resonances. This also allows us to examine how the coupling between the two channels modifies the elastic $\rho\pi$ amplitude and the effective $K^\ast\bar K$ interaction. For the diagonal kernels, we adopt the Weinberg--Tomozawa interaction of Eq.~\eqref{Eq:wt}, with $C_{11}=-2$ and $C_{22}=-1$. For the transition kernel, we approximate its scalar coefficient by a constant over the fit interval and write
\begin{equation}
    V_{12}=V_{21}=\tilde{c}_{12}\,
    \epsilon\cdot\epsilon^{\prime}.
\end{equation}
The full interaction kernel is then iterated using Eq.~\eqref{Eq:BS} to obtain the elastic amplitude $T_{11}$ and the transition amplitude $T_{21}$ for $K^\ast\bar K\to\rho\pi$.

\begin{figure}[htbp]
    \centering
    \includegraphics[scale=0.50]{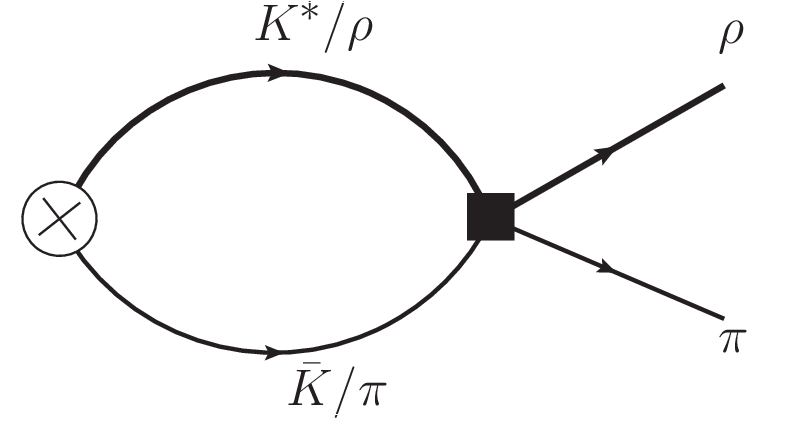}
    \caption{Diagrammatic representation of the $\rho\pi$ production amplitude in $\gamma p\to 3\pi n$ through coupled-channel rescattering. The crossed circle denotes the production source, and the square represents the coupled-channel scattering amplitude connecting the intermediate $\rho\pi$ and $K^\ast\bar K$ channels to the final $\rho\pi$ state.} \label{Fig:product3}
\end{figure}

As illustrated in Fig.~\ref{Fig:product3}, the production source couples to the $\rho\pi$ and $K^\ast\bar K$ channels with strengths $P_1$ and $P_2$, respectively. Both intermediate states can contribute to the final $\rho \pi$ spectrum through rescattering, and we absorb the production vertices and the associated production loops into energy-independent coefficients $\lambda_1$ and $\lambda_2$. Then, the production amplitude then can be written as
\begin{eqnarray}
    \mathcal{M}_3(w) &=& P_1\hat{G}_{11}T_{11} + P_2\hat{G}_{22}T_{21} \nonumber \\
    &\simeq& \lambda_1T_{11}(w) + \lambda_2T_{21}(w).  \label{eq:coupledChannel}
\end{eqnarray}

\begin{figure}[htbp]
    \centering
    \includegraphics[scale=0.60]{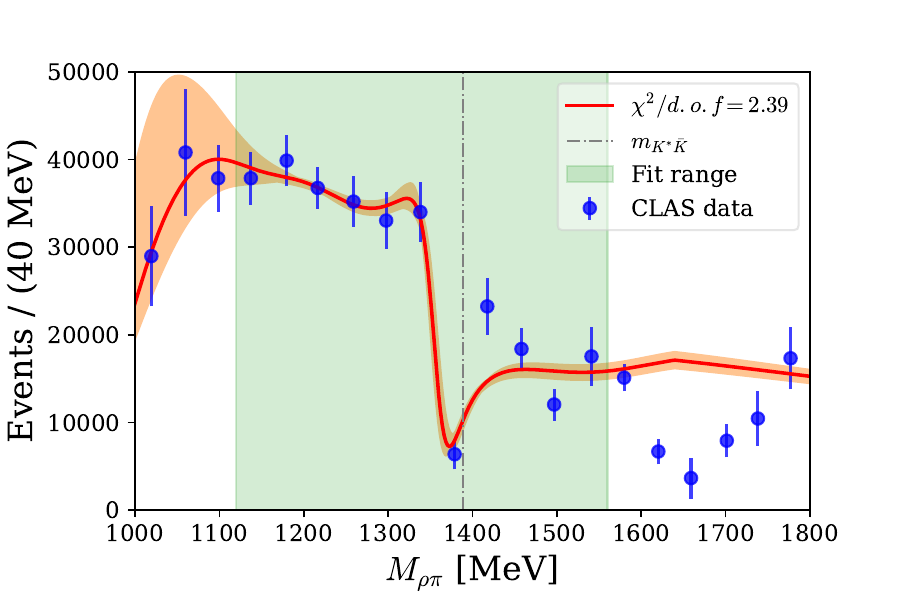}
\caption{As in Fig.~\ref{Fig:fit1} but for the fit using the coupled-channel production amplitude in Eq.~\eqref{eq:coupledChannel}.}
    \label{Fig:prediction_coupledChannelGam}
\end{figure}

The fit to the CLAS $1^{++}$ $\rho\pi$ $S$-wave intensity is shown in Fig.~\ref{Fig:prediction_coupledChannelGam}, with the fitted parameters listed in Table~\ref{tab:table3}. It is found that the coupled-channel model captures both the broad enhancement at low masses and the pronounced dip below the $K^\ast\bar K$ threshold, yielding $\chi^2/\mathrm{d.o.f.}=2.39$. The fit quality is somewhat poorer than in the above two preceding parametrizations, particularly in the region immediately above the dip. Compared with Figs.~\ref{Fig:fit1} and~\ref{Fig:fit2}, the coupled-channel description produces a more pronounced low-mass maximum and a relatively flat spectrum above $1.50 \,\mathrm{GeV}$.

\begin{table}[htbp]
    \centering
    \caption{Fitted parameters of the coupled-channel model in Eq.~\eqref{eq:coupledChannel}. The subtraction constants are defined at
    $\mu=1\,\mathrm{GeV}$.}
    \label{tab:table3}
    \renewcommand{\arraystretch}{1.2}
    \begin{tabular}{|c|c|c|}
        \hline
        \hline
        $a_1(\mu)$ & $a_2(\mu)$
        & $\tilde{c}_{12}$ \\
        \hline
        $-1.40\pm0.35$ & $-3.58\pm0.12$
        & $22.4\pm2.9$ \\
        \hline
        $\lambda_1$ & $\lambda_2$ & \\
        \hline
        $-20.30\pm0.60$ & $-7.80\pm1.50$ & \\
        \hline
        \hline
    \end{tabular}
\end{table}

The fitted $\rho\pi$ subtraction constant, $a_1(\mu)=-1.40\pm0.35$, is consistent with the values $-1.24$ and $-1.60$ obtained at the
$\rho\pi$ threshold for $q_{\max}=0.8$ and $1.0\,\mathrm{GeV}$, respectively. The attractive WT interaction in the $\rho\pi$ channel can thus accommodate the broad low-mass enhancement with a subtraction constant compatible with the threshold-matched range. In contrast, the fitted $K^\ast\bar K$ subtraction constant, $a_2(\mu)=-3.58\pm0.12$, is more negative than the corresponding threshold-matched values, $-1.28$ and $-1.63$. Its magnitude is also larger than that obtained in the previous fit, $a_2(\mu)=-3.09\pm0.15$. The inclusion of nonperturbative transitions between the two channels therefore does not alleviate the preference for a large negative subtraction constant within the present parametrization. Both fits favor values more negative than the critical value $a(\mu)_{\rm crit} \simeq -2.4$ obtained in the single-channel limit in Eq.~\eqref{eq:critical_au}. Given the weak WT attraction in the isovector $K^\ast\bar K$ channel, the large negative subtraction constant indicates that additional dynamical contributions may be required to account for the near-threshold structure. In the present model, $a_2(\mu)$ may partly compensate for the energy dependence omitted in the transition kernel and production coefficients. Furthermore, the fitted ratio $|\tilde{c}_{12}/V_{22}|=0.44 \pm 0.06$ at the $K^\ast \bar K$ mass threshold indicates that the transition interaction is appreciable relative to the elastic $K^\ast\bar K$ interaction. It is therefore instructive to examine how the
coupling between the two channels manifests itself in the individual scattering amplitudes.

\begin{figure}[htbp]
    \centering
    \includegraphics[scale=0.33]{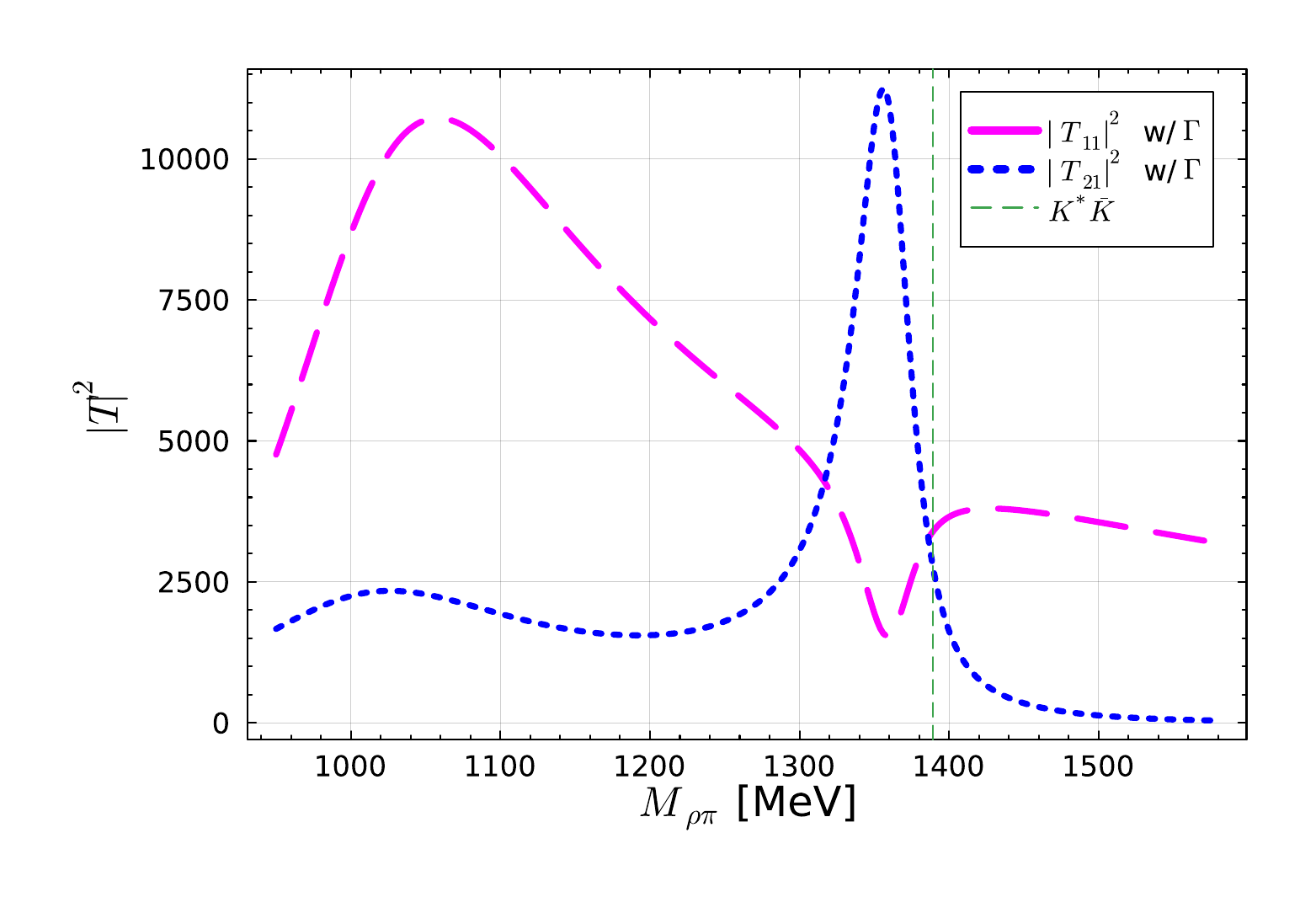}
    \caption{Squared magnitudes of the elastic $\rho\pi \to \rho\pi$ amplitude $T_{11}$ and the transition amplitude $T_{21}$ for $K^\ast\bar K\to\rho\pi$, calculated using the central values in Table~\ref{tab:table3}. The vector-meson widths are included in the
    loop functions through the complex-mass prescription. The vertical dash-dotted line indicates the nominal $K^\ast\bar K$ threshold.}
    \label{Fig:TsqGam}
\end{figure}

Taking out the common polarization factors, the solution of Eq.~\eqref{Eq:BS} is given by
\begin{eqnarray}
    T_{11}    &=& \frac{V_{11}(1-V_{22}\hat{G}_{22})
    +V_{12}^2\hat{G}_{22}}{D}, \label{eq:T11}\\
    T_{21}  &=& \frac{V_{12}}{D}, \label{eq:T21}
\end{eqnarray}
where the common denominator is
\begin{equation}
\begin{aligned}
    D =  (1-V_{11}\hat{G}_{11})(1-V_{22}\hat{G}_{22}) - V_{12}^2\hat{G}_{11}\hat{G}_{22}.
\end{aligned}
\label{eq:commonD}
\end{equation}
The squared two-body scattering amplitudes obtained with the central values of these fit parameters listed in Table~\ref{tab:table3} are shown in Fig.~\ref{Fig:TsqGam}. One can see that the $|T_{11}|^2$ exhibits a broad enhancement around $1.05\,\mathrm{GeV}$, associated with the attractive $\rho \pi$ interaction. This behavior is qualitatively consistent with previous studies of the $a_1(1260)$ based on the chiral unitary approach and three-body scattering~\cite{Roca:2005nm,Mai:2021nul}. A particularly interesting feature emerges around $1.36\,\mathrm{GeV}$, below the nominal $K^\ast \bar K$ threshold, where $|T_{11}|^2$ develops a local minimum while $|T_{21}|^2$ exhibits a narrow peak. The simultaneous appearance of a dip and a peak in the two scattering amplitudes can be understood from their analytic structure.

Although the two amplitudes of $T_{11}$ and $T_{21}$ share the same denominator, their numerators have different energy dependences. A reduction in the factor $|D|$ can enhance the transition amplitude $T_{21}$, while a simultaneous cancellation between the two terms in the numerator of $T_{11}$ can suppress the elastic amplitude~\cite{Dong:2020hxe}. This provides a mechanism for the contrasting line shapes observed in Fig.~\ref{Fig:TsqGam}.

The distinction between the elastic and transition amplitudes is particularly relevant to the production process. With the fitted production
coefficients in Table~\ref{tab:table3}, the two contributions $A(w)=\lambda_1T_{11}(w)$ and $B(w)=\lambda_2T_{21}(w)$ become comparable in
magnitude near the elastic minimum. Their interference term is
\begin{equation}
\begin{aligned}
    I_{\rm int}(w)
    & = 2\,\mathrm{Re}\!\left[A^\ast(w)B(w)\right] \\
    & =2|A(w)||B(w)|\cos\Delta\phi(w),
\end{aligned}
\label{eq:interference}
\end{equation}
where $\Delta\phi(w)=\arg[B(w)/A(w)]$. For amplitudes of comparable magnitude, a relative phase close to $\pi$ can produce a deep minimum
in the coherent intensity, whereas a relative phase close to zero would fill the elastic dip. The position and depth of the observed dip thus
depend on both the coupled-channel scattering dynamics and the relative production strengths. In particular, the minimum of the production can occur at a different energy from the minimum of $|T_{11}|^2$. The narrow enhancement in $|T_{21}|^2$ suggests that the $K^\ast\bar K$ channel may play an important role in the formation of the dip. Its interpretation in terms of a near-threshold quasibound state, however, remains sensitive to the relatively large negative subtraction constant. New precise expermental data across the dip, together with a complementary amplitude analysis of the $K^\ast\bar K$ contribution to the $K\bar K\pi$ final state, would help constrain the underlying
scattering dynamics and test whether a coupled-channel amplitude can account for the structures in both final states.

\subsection{Interference and the depth of the dip} \label{sec:dip_depth}

The coupled-channel analysis provides an opportunity to investigate how the depth of the dip is related to the underlying scattering dynamics and the production mechanism. As discussed above, the two contributions $A(w)=\lambda_1T_{11}(w)$ and $B(w)=\lambda_2T_{21}(w)$ become comparable in magnitude near the minimum of the elastic transition. To quantify the suppression due to interference, we introduce the ratio,
\begin{equation}
\begin{aligned}
\mathcal{S}(w) &= \frac{|A(w)+B(w)|^2}{|A(w)|^2+|B(w)|^2} \\
&=\frac{(1-r)^2+4r\cos^2(\Delta\phi/2)}{1+r^2},
\end{aligned}
\label{eq:dip_suppression}
\end{equation}
where $r=|B/A|$ and $\Delta\phi=\arg(B/A)$. The suppression factor satisfies $0\leq\mathcal{S}\leq2$, with complete cancellation occurring for $r=1$ and $\Delta\phi=\pi$ modulo $2\pi$. The two terms in the numerator quantify the residual intensity arising from the magnitude imbalance and the deviation from opposite phase, respectively. In the vicinity of complete cancellation, we write $r=1+\epsilon$ and $\Delta\phi=\pi+\delta$, with $|\epsilon|,|\delta|\ll1$. Expanding Eq.~\eqref{eq:dip_suppression} to second order yields
\begin{equation}
    \mathcal{S}(w) \simeq \frac{1}{2}\left(\epsilon^2+\delta^2\right).
    \label{eq:dip_expansion}
\end{equation}
Thus, both the relative magnitude and the relative phase of the two amplitudes control the residual intensity near a deep minimum. Small variations in either quantity can considerably modify the relative depth of the dip when the cancellation is nearly complete.

A further insight follows from the analytic structure of the coupled-channel amplitudes in Eqs.~\eqref{eq:T11} and \eqref{eq:T21}. Their ratio takes the form
\begin{equation}
    \frac{B}{A}    =\frac{\lambda_2}{\lambda_1}\frac{V_{12}}{V_{11}+(V_{12}^2-V_{11}V_{22})\hat{G}_{22}}.
    \label{eq:amplitude_ratio}
\end{equation}
The denominator of the two scattering amplitudes cancels in this ratio. Consequently, the normalized interference pattern depends explicitly
on the relative production strength, the interaction kernels, and the $K^\ast\bar K$ loop function. The denominator still governs the overall energy dependence of the scattering amplitudes and contributes to the observed production. This distinction implies that the position of a pole, the minimum of the elastic transition, and the point of strongest interference can occur at different energies. Besides, Eq.~\eqref{eq:amplitude_ratio} also illustrates why the depth of the dip is sensitive to the treatment of the $K^\ast\bar K$ threshold. A variation in the loop function $\hat{G}_{22}$ modifies both the magnitude and phase of $B/A$, thereby changing the cancellation condition. The dip can therefore provide complementary information on the transition interaction and the dynamics around the $K^* \bar{K}$ mass threshold.

\subsection{Sensitivity to the $K^\ast\bar K$ mass threshold} \label{sec:threshold_sensitivity}

As discussed above, the relative magnitude and phase of the two production amplitudes $T_{11}$ and $T_{21}$ depend explicitly on the $K^\ast\bar K$ loop function. This dependence motivates an investigation of how the position and depth of the dip respond to variations
in the treatment of the $K^\ast\bar K$ threshold. Such an investigation is particularly relevant given that the physical width of the $K^\ast$, $\Gamma_{K^\ast}\simeq50\,\mathrm{MeV}$, is comparable to both the experimental mass-bin width of $40\,\mathrm{MeV}$ and the energy scale associated with the narrow structure in the analyses. To assess this sensitivity, we repeat the coupled-channel fit with two alternative complex-mass inputs for the $K^\ast$ in the loop function,
\begin{equation}
    m_{K^\ast}^{(\pm)}    =m_{K^\ast}^{\mathrm{phy}}    \pm\frac{\Gamma_{K^\ast}}{2}    -i\frac{\Gamma_{K^\ast}}{2}.
    \label{eq:Kstar_mass_variation}
\end{equation}
The real part of the $K^\ast$ mass is shifted by half of its physical width, while the imaginary part is fixed. The separation between the two nominal thresholds is therefore approximately $50\,\mathrm{MeV}$. All five parameters of the coupled-channel model are readjusted for each mass input. This variation provides a sensitivity test of the complex-mass prescription.

\begin{table}[htbp]
    \centering
    \caption{Dependence of the fitted subtraction constants and the fit quality on the real part of the $K^\ast$ mass entering the loop function. The imaginary part is fixed at $-\Gamma_{K^\ast}/2$ in all three cases.}  \label{tab:threshold_sensitivity}
    \begin{tabular}{c c c c}
        \hline
        \hline
        $\Delta m_{K^\ast}$ &
        $a_1(\mu)$ &
        $a_2(\mu)$ &
        $\chi^2/\mathrm{d.o.f.}$ \\
        \hline
        $-\Gamma_{K^\ast}/2$
        & $-1.10\pm0.40$
        & $-3.37\pm0.09$
        & $3.62$ \\
        $0$
        & $-1.40\pm0.35$
        & $-3.58\pm0.12$
        & $2.39$ \\
        $+\Gamma_{K^\ast}/2$
        & $-1.38\pm0.30$
        & $-3.70\pm0.15$
        & $2.62$ \\
        \hline
        \hline
    \end{tabular}
\end{table}

\begin{figure*}[htbp]
    \centering
    \includegraphics[width=0.48\textwidth]
    {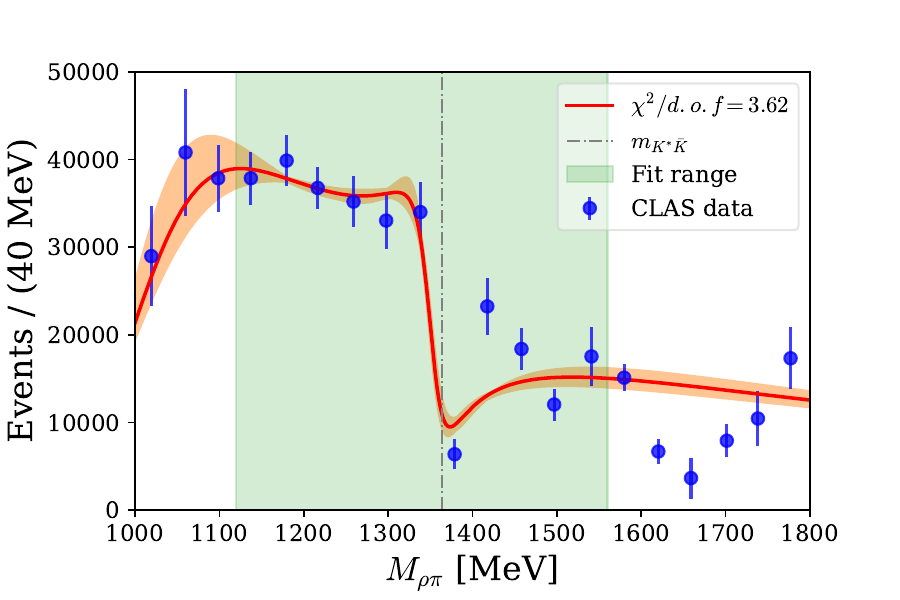}
    \hfill
    \includegraphics[width=0.48\textwidth]
    {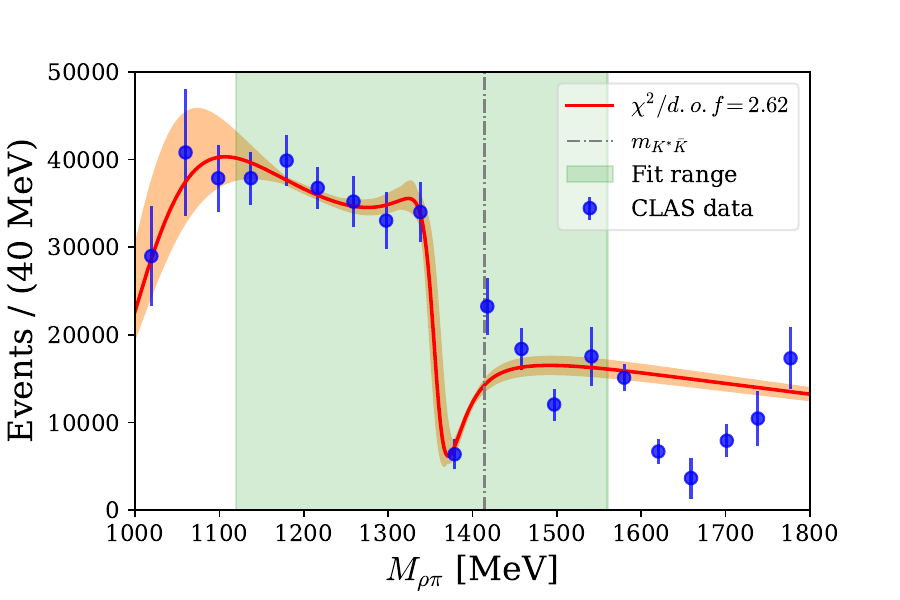}
\caption{Fits to the CLAS $1^{++}$ $\rho\pi$ $S$-wave intensity with the complex-mass inputs $m_{K^\ast}^{(-)}$ (left) and $m_{K^\ast}^{(+)}$ (right) in the $K^\ast\bar K$ loop function. The vertical dash-dotted lines indicate the corresponding $K^\ast\bar K$ thresholds, $m_K+\operatorname{Re}m_{K^\ast}^{(\pm)}$. The shaded vertical bands indicate the fit interval. The red curves and the surrounding bands represent the fitted line shapes and their uncertainties, respectively.}
    \label{Fig:prediction_coupledChannelGamL}
\end{figure*}

The fitted subtraction constants are compared in Table~\ref{tab:threshold_sensitivity}, where $\Delta m_{K^\ast}=\operatorname{Re}m_{K^\ast}
-m_{K^\ast}^{\mathrm{phy}}$. The values of $a_1(\mu)$ remain compatible within uncertainties for the three mass inputs. While for the central value of $a_2(\mu)$, it exhibits a systematic variation, becoming more negative as the real part of the $K^\ast$ mass increases. This tendency suggests that the variation of $a_2(\mu)$ partly compensates for the upward shift of the threshold, helping to maintain the near-threshold structure in the mass region favored by the data. As shown in Fig.~\ref{Fig:prediction_coupledChannelGamL}, both refits retain the broad low-mass enhancement and the pronounced dip around $1.38\,\mathrm{GeV}$. An interesting feature is that the displacement of the fitted minimum is considerably smaller than the shift of the nominal $K^\ast\bar K$ threshold. The depth of the dip and the subsequent recovery of the lineshape exhibit a more pronounced sensitivity to the mass input of $K^*$. In particular, the higher mass input provides a
better description of the low-yield bin near $1.38\,\mathrm{GeV}$ than the lower mass input, with the corresponding $\chi^2/\mathrm{d.o.f.}$
decreasing from $3.62$ to $2.62$. For comparison, the fit with the physical $K^\ast$ mass yields $\chi^2/\mathrm{d.o.f.}=2.39$.

The product $\lambda_2\tilde{c}_{12}$ remains negative in both refits with $m_{K^\ast}^{(\pm)} = m_{K^\ast}^{\mathrm{phy}} \pm \Gamma_{K^\ast}/2 - i\Gamma_{K^\ast}/2$. However, as indicated by Eq.~\eqref{eq:amplitude_ratio}, the interference pattern also depends on the complex loop function and the relative production strength. The magnitude and phase of the amplitude ratio can therefore change with the threshold input even when the sign of $\lambda_2\tilde{c}_{12}$ is preserved. The solution with the higher $K^\ast$ mass input and the more negative $a_2(\mu)$ also exhibits a narrower peak in $|T_{21}|^2$. This correlation is observed between the refitted solutions, in which several parameters vary simultaneously.


The sensitivity of the fit to the low-yield bin near $1.38\,\mathrm{GeV}$ also illustrates the difficulty of resolving a localized threshold
structure with the present mass binning. To illustrate the momentum scale involved, in the stable-$K^\ast$ limit the relative momentum just
above the nominal threshold is
\begin{equation}
    q\simeq\sqrt{2\mu_{\rm red}(w-w_{\rm th})},
    \label{eq:threshold_momentum}
\end{equation}
where $\mu_{\rm red}=m_{K^\ast}m_K/(m_{K^\ast}+m_K)$ is the reduced mass and $w_{\rm th}=m_{K^\ast}+m_K$. Over an interval extending $40\,\mathrm{MeV}$ above threshold, the relative momentum increases from zero to approximately $160\,\mathrm{MeV}$. A mass bin of this width can therefore average over appreciable variations in the magnitude and phase of the transition amplitude. A small shift of the minimum can also redistribute the suppression among neighboring bins and affect the overall fit quality. In the present CLAS spectrum, the yield in the
$40\,\mathrm{MeV}$ bin containing the dip constrains the integrated suppression, while the precise position of the minimum and the detailed shape of the recovery remain weakly resolved. Future more precise measurements would provide a more discriminating test of whether an energy-dependent transition kernel can accommodate the observed line shape with $a_2(\mu)$ closer to the threshold-matched range.


\subsection{A possible connection to the $a_1(1420)$ state} \label{sec:a1420_connection}

In Ref.~\cite{Yan:2025bez}, it was found that the interplay between the triangle mechanism and pole-enhanced $K^\ast\bar K$ rescattering could account qualitatively for the $a_1(1420)$ enhancement observed by COMPASS in the $f_0(980)\pi$ $P$ wave. The CLAS photoproduction data provide a complementary opportunity to investigate the isovector $K^\ast\bar K$ interaction. Both the $\rho\pi$ $S$ wave and the $f_0(980)\pi$ $P$ wave carry the quantum numbers $I^G(J^{PC})=1^-(1^{++})$, and both exhibit pronounced structures in the vicinity of the nominal $K^\ast\bar K$ threshold. This raises the question of whether the same underlying $K^\ast\bar K$ dynamics can manifest itself as an enhancement in one channel and a suppression in the other.

The two $\rho \pi$ and $f_0(980)\pi$ channels probe the $K^\ast\bar K$ interaction through different production and transition mechanisms. In the $f_0(980)\pi$ channel, the triangle singularity associated with the $K^\ast K\bar K$ intermediate state enhances the transition amplitude in a limited kinematic region, while the $K^\ast\bar K$ final-state interaction modifies the resulting line shape~\cite{Yan:2025bez}. In the $\rho\pi$ channel, the broad contribution associated with the $a_1(1260)$ resonance provides a sizable
amplitude with which the $K^\ast\bar K$ rescattering contribution can interfere. The two final states therefore offer complementary probes of the near-threshold dynamics.

The present analysis shows that the higher-mass Breit--Wigner component has a fitted width of approximately $30\,\mathrm{MeV}$, and the coupled-channel fit produces a narrow enhancement in $|T_{21}|^2$ near the minimum of $|T_{11}|^2$. Both features suggest a more rapid energy variation than that characterized by the Breit--Wigner width of $161^{+11}_{-14}\,\mathrm{MeV}$ extracted for the $a_1(1420)$ in the COMPASS resonance-model analysis~\cite{COMPASS:2018uzl}. The interference mechanism discussed in Sec.~\ref{sec:dip_depth} provides a possible origin for part of this difference. As in Eqs.~\eqref{eq:dip_suppression} and~\eqref{eq:amplitude_ratio}, the suppression in the $\rho\pi$ production depends on the energy interval over which the two production amplitudes have comparable magnitudes and nearly opposite phases. The common denominator of the coupled-channel amplitudes cancels in their ratio, allowing the scale of the normalized suppression
to differ from the width associated with a nearby pole. Consequently, the $\rho\pi$ minimum and the $f_0(980)\pi$ enhancement can differ in both position and apparent width even if they receive contributions from a common near-threshold interaction.

A quantitative difficulty, however, emerges from the strength of the $K^\ast\bar K$ interaction. In Ref.~\cite{Yan:2025bez}, the threshold-matched subtraction constants $-1.28$ and $-1.63$ at $\mu=1\,\mathrm{GeV}$. The present fits favor substantially more negative values, $a_2(\mu)=-3.09\pm0.15$ in the Breit--Wigner plus rescattering model and $a_2(\mu)=-3.58\pm0.12$ in the coupled-channel model. These values lie on opposite sides of the critical subtraction constant as discussed in Eq.~\eqref{eq:critical_au}. The difference indicates that the two analyses favor different near-threshold pole structures within their respective approximations. Whether this discrepancy can be reduced by a more realistic treatment of the transition kernel, the production mechanism, and the finite width of the $K^\ast$ remains an open question.

It is hope that the further simultaneous analysis of the $\rho\pi$ $S$-wave transition and the $f_0(980)\pi$ $P$-wave transition will pin down this issue. And  complementary measurements of the $K^\ast\bar K$ contribution to the $K\bar K\pi$ final state would further constrain the underlying scattering amplitude. Such studies could establish whether the two structures share a common dynamical origin and clarify the role of the isovector $K^\ast\bar K$ interaction in the $a_1(1420)$ region.


\section{Summary}\label{sec:IV}

In this work, we have investigated the pronounced dip around $1.38\,\mathrm{GeV}$ in the $1^{++}$ $\rho\pi$ $S$-wave intensity observed by the CLAS Collaboration in the photoproduction of $\gamma p\to 3\pi n$. The proximity of this structure to the nominal $K^\ast\bar K$ threshold motivates an investigation of the role of the isovector $K^\ast\bar K$ interaction and its possible connection to the $a_1(1420)$ state. Three complementary parametrizations have been considered to explore the underlying mechanism.

The phenomenological two-Breit--Wigner fit reveals a pronounced separation of energy scales between the broad contribution associated with the $a_1(1260)$ and a higher-mass component with a fitted mass of $(1366\pm10)\,\mathrm{MeV}$ and a width of $(30.00\pm5.47)\,\mathrm{MeV}$. The latter lies approximately $20\,\mathrm{MeV}$ below the nominal $K^\ast\bar K$ threshold. Replacing this component with a $K^\ast\bar K$ rescattering amplitude yields a comparable description of the spectrum with one fewer free parameter. This suggests that the rapid energy dependence associated with the dip can be accommodated by near-threshold rescattering without introducing a second explicit Breit--Wigner resonance. We have further investigated the $\rho\pi$ and $K^\ast\bar K$ interactions within a coupled-channel framework based on the Weinberg--Tomozawa interaction. The resulting amplitudes exhibit a broad enhancement in the elastic $\rho\pi$ channel and a distinctive near-threshold behavior, where a local minimum in $|T_{\rho \pi \to \rho \pi}|^2$ coincides approximately with a narrow peak in $|T_{K^* \bar{K}\to \rho \pi}|^2$. Although the two amplitudes share a common denominator, their different numerator structures allow the same coupled-channel dynamics to manifest itself as a suppression in one amplitude and an enhancement in the other. The interference between the two production paths further modifies the position and depth of the dip. Consequently, the apparent energy scale of the suppression can differ from the width associated with a nearby pole.

An important finding is that both rescattering descriptions favor a substantially more negative $K^\ast\bar K$ subtraction constant than the values obtained from threshold matching. This preference persists under variations of the $K^\ast$ mass input in the loop function. Given the relatively weak WT attraction in the isovector $K^\ast\bar K$ channel, the extracted subtraction constants may partly compensate for dynamical contributions omitted in the present simplified parametrizations. The remaining discrepancies with the data and the sensitivity of the fit to the low-yield bin near the threshold further limit a quantitative determination of the underlying pole structure.

The CLAS dip provides a complementary perspective on the $a_1(1420)$ enhancement observed by COMPASS in the $f_0(980)\pi$ $P$ wave. The two structures may share a common origin in the near-threshold $K^\ast\bar K$ dynamics, with their different line shapes arising from the interplay of rescattering, interference, and the channel-dependent transition mechanisms. Establishing such a connection requires a consistent description of both processes with a common $K^\ast\bar K$ interaction. In particular, measurements of the $\rho\pi$ intensity and phase motion with finer mass binning across the dip, together with a complementary amplitude analysis of the $K\bar K\pi$ final state, would provide valuable constraints on the isovector $K^\ast\bar K$ interaction and help clarify the nature of the $a_1(1420)$ state.

\begin{acknowledgments}
This research is partly supported by the National Key R\&D Program of China under Grant No. 2023YFA1606703 and the National Natural Science Foundation of China under Grants Nos. 12305096, 12435007, 12361141819, and 12575094; the Fundamental Research Funds for the Central Universities under Grant No. SWU-XDJH202304, No. SWU-KQ25016 and Chongqing Natural Science Foundation under Project No. CSTB2025NSCQ-GPX0516.
\end{acknowledgments}


\begin{thebibliography}{61}%
\makeatletter
\providecommand \@ifxundefined [1]{%
 \@ifx{#1\undefined}
}%
\providecommand \@ifnum [1]{%
 \ifnum #1\expandafter \@firstoftwo
 \else \expandafter \@secondoftwo
 \fi
}%
\providecommand \@ifx [1]{%
 \ifx #1\expandafter \@firstoftwo
 \else \expandafter \@secondoftwo
 \fi
}%
\providecommand \natexlab [1]{#1}%
\providecommand \enquote  [1]{``#1''}%
\providecommand \bibnamefont  [1]{#1}%
\providecommand \bibfnamefont [1]{#1}%
\providecommand \citenamefont [1]{#1}%
\providecommand \href@noop [0]{\@secondoftwo}%
\providecommand \href [0]{\begingroup \@sanitize@url \@href}%
\providecommand \@href[1]{\@@startlink{#1}\@@href}%
\providecommand \@@href[1]{\endgroup#1\@@endlink}%
\providecommand \@sanitize@url [0]{\catcode `\\12\catcode `\$12\catcode
  `\&12\catcode `\#12\catcode `\^12\catcode `\_12\catcode `\%12\relax}%
\providecommand \@@startlink[1]{}%
\providecommand \@@endlink[0]{}%
\providecommand \url  [0]{\begingroup\@sanitize@url \@url }%
\providecommand \@url [1]{\endgroup\@href {#1}{\urlprefix }}%
\providecommand \urlprefix  [0]{URL }%
\providecommand \Eprint [0]{\href }%
\providecommand \doibase [0]{http://dx.doi.org/}%
\providecommand \selectlanguage [0]{\@gobble}%
\providecommand \bibinfo  [0]{\@secondoftwo}%
\providecommand \bibfield  [0]{\@secondoftwo}%
\providecommand \translation [1]{[#1]}%
\providecommand \BibitemOpen [0]{}%
\providecommand \bibitemStop [0]{}%
\providecommand \bibitemNoStop [0]{.\EOS\space}%
\providecommand \EOS [0]{\spacefactor3000\relax}%
\providecommand \BibitemShut  [1]{\csname bibitem#1\endcsname}%
\let\auto@bib@innerbib\@empty
\bibitem [{\citenamefont {Takahashi}\ \emph {et~al.}(2026)\citenamefont
  {Takahashi} \emph {et~al.}}]{ParticleDataGroup:2026mpi}%
  \BibitemOpen
  \bibfield  {author} {\bibinfo {author} {\bibfnamefont {F.}~\bibnamefont
  {Takahashi}} \emph {et~al.} (\bibinfo {collaboration} {Particle Data
  Group}),\ }\href {\doibase 10.1142/s0217751x26300115} {\bibfield  {journal}
  {\bibinfo  {journal} {Int. J. Mod. Phys. A}\ }\textbf {\bibinfo {volume}
  {41}},\ \bibinfo {pages} {2630011} (\bibinfo {year} {2026})}\BibitemShut
  {NoStop}%
\bibitem [{\citenamefont {Guo}\ \emph {et~al.}(2018)\citenamefont {Guo},
  \citenamefont {Hanhart}, \citenamefont {Mei{\ss}ner}, \citenamefont {Wang},
  \citenamefont {Zhao},\ and\ \citenamefont {Zou}}]{Guo:2017jvc}%
  \BibitemOpen
  \bibfield  {author} {\bibinfo {author} {\bibfnamefont {F.-K.}\ \bibnamefont
  {Guo}}, \bibinfo {author} {\bibfnamefont {C.}~\bibnamefont {Hanhart}},
  \bibinfo {author} {\bibfnamefont {U.-G.}\ \bibnamefont {Mei{\ss}ner}},
  \bibinfo {author} {\bibfnamefont {Q.}~\bibnamefont {Wang}}, \bibinfo {author}
  {\bibfnamefont {Q.}~\bibnamefont {Zhao}}, \ and\ \bibinfo {author}
  {\bibfnamefont {B.-S.}\ \bibnamefont {Zou}},\ }\href {\doibase
  10.1103/RevModPhys.90.015004} {\bibfield  {journal} {\bibinfo  {journal}
  {Rev. Mod. Phys.}\ }\textbf {\bibinfo {volume} {90}},\ \bibinfo {pages}
  {015004} (\bibinfo {year} {2018})},\ \bibinfo {note} {[Erratum: Rev.Mod.Phys.
  94, 029901 (2022)]},\ \Eprint {http://arxiv.org/abs/1705.00141}
  {arXiv:1705.00141 [hep-ph]} \BibitemShut {NoStop}%
\bibitem [{\citenamefont {Cheng}(2012)}]{Cheng:2011pb}%
  \BibitemOpen
  \bibfield  {author} {\bibinfo {author} {\bibfnamefont {H.-Y.}\ \bibnamefont
  {Cheng}},\ }\href {\doibase 10.1016/j.physletb.2011.12.013} {\bibfield
  {journal} {\bibinfo  {journal} {Phys. Lett. B}\ }\textbf {\bibinfo {volume}
  {707}},\ \bibinfo {pages} {116} (\bibinfo {year} {2012})},\ \Eprint
  {http://arxiv.org/abs/1110.2249} {arXiv:1110.2249 [hep-ph]} \BibitemShut
  {NoStop}%
\bibitem [{\citenamefont {Chen}\ \emph
  {et~al.}(2015{\natexlab{a}})\citenamefont {Chen}, \citenamefont {Pang},
  \citenamefont {Liu},\ and\ \citenamefont {Matsuki}}]{Chen:2015iqa}%
  \BibitemOpen
  \bibfield  {author} {\bibinfo {author} {\bibfnamefont {K.}~\bibnamefont
  {Chen}}, \bibinfo {author} {\bibfnamefont {C.-Q.}\ \bibnamefont {Pang}},
  \bibinfo {author} {\bibfnamefont {X.}~\bibnamefont {Liu}}, \ and\ \bibinfo
  {author} {\bibfnamefont {T.}~\bibnamefont {Matsuki}},\ }\href {\doibase
  10.1103/PhysRevD.91.074025} {\bibfield  {journal} {\bibinfo  {journal} {Phys.
  Rev. D}\ }\textbf {\bibinfo {volume} {91}},\ \bibinfo {pages} {074025}
  (\bibinfo {year} {2015}{\natexlab{a}})},\ \Eprint
  {http://arxiv.org/abs/1501.07766} {arXiv:1501.07766 [hep-ph]} \BibitemShut
  {NoStop}%
\bibitem [{\citenamefont {Roca}\ \emph {et~al.}(2005)\citenamefont {Roca},
  \citenamefont {Oset},\ and\ \citenamefont {Singh}}]{Roca:2005nm}%
  \BibitemOpen
  \bibfield  {author} {\bibinfo {author} {\bibfnamefont {L.}~\bibnamefont
  {Roca}}, \bibinfo {author} {\bibfnamefont {E.}~\bibnamefont {Oset}}, \ and\
  \bibinfo {author} {\bibfnamefont {J.}~\bibnamefont {Singh}},\ }\href
  {\doibase 10.1103/PhysRevD.72.014002} {\bibfield  {journal} {\bibinfo
  {journal} {Phys. Rev. D}\ }\textbf {\bibinfo {volume} {72}},\ \bibinfo
  {pages} {014002} (\bibinfo {year} {2005})},\ \Eprint
  {http://arxiv.org/abs/hep-ph/0503273} {arXiv:hep-ph/0503273} \BibitemShut
  {NoStop}%
\bibitem [{\citenamefont {Geng}\ \emph {et~al.}(2007)\citenamefont {Geng},
  \citenamefont {Oset}, \citenamefont {Roca},\ and\ \citenamefont
  {Oller}}]{Geng:2006yb}%
  \BibitemOpen
  \bibfield  {author} {\bibinfo {author} {\bibfnamefont {L.~S.}\ \bibnamefont
  {Geng}}, \bibinfo {author} {\bibfnamefont {E.}~\bibnamefont {Oset}}, \bibinfo
  {author} {\bibfnamefont {L.}~\bibnamefont {Roca}}, \ and\ \bibinfo {author}
  {\bibfnamefont {J.~A.}\ \bibnamefont {Oller}},\ }\href {\doibase
  10.1103/PhysRevD.75.014017} {\bibfield  {journal} {\bibinfo  {journal} {Phys.
  Rev. D}\ }\textbf {\bibinfo {volume} {75}},\ \bibinfo {pages} {014017}
  (\bibinfo {year} {2007})},\ \Eprint {http://arxiv.org/abs/hep-ph/0610217}
  {arXiv:hep-ph/0610217} \BibitemShut {NoStop}%
\bibitem [{\citenamefont {Clymton}\ and\ \citenamefont
  {Kim}(2022)}]{PhysRevD.106.114015}%
  \BibitemOpen
  \bibfield  {author} {\bibinfo {author} {\bibfnamefont {S.}~\bibnamefont
  {Clymton}}\ and\ \bibinfo {author} {\bibfnamefont {H.-C.}\ \bibnamefont
  {Kim}},\ }\href {\doibase 10.1103/PhysRevD.106.114015} {\bibfield  {journal}
  {\bibinfo  {journal} {Phys. Rev. D}\ }\textbf {\bibinfo {volume} {106}},\
  \bibinfo {pages} {114015} (\bibinfo {year} {2022})}\BibitemShut {NoStop}%
\bibitem [{\citenamefont {Wang}(2014)}]{Wang:2014bua}%
  \BibitemOpen
  \bibfield  {author} {\bibinfo {author} {\bibfnamefont {Z.-G.}\ \bibnamefont
  {Wang}},\ }\href@noop {} {\  (\bibinfo {year} {2014})},\ \Eprint
  {http://arxiv.org/abs/1401.1134} {arXiv:1401.1134 [hep-ph]} \BibitemShut
  {NoStop}%
\bibitem [{\citenamefont {Chen}\ \emph
  {et~al.}(2015{\natexlab{b}})\citenamefont {Chen}, \citenamefont {Cui},
  \citenamefont {Chen}, \citenamefont {Steele}, \citenamefont {Liu},\ and\
  \citenamefont {Zhu}}]{Chen:2015fwa}%
  \BibitemOpen
  \bibfield  {author} {\bibinfo {author} {\bibfnamefont {H.-X.}\ \bibnamefont
  {Chen}}, \bibinfo {author} {\bibfnamefont {E.-L.}\ \bibnamefont {Cui}},
  \bibinfo {author} {\bibfnamefont {W.}~\bibnamefont {Chen}}, \bibinfo {author}
  {\bibfnamefont {T.~G.}\ \bibnamefont {Steele}}, \bibinfo {author}
  {\bibfnamefont {X.}~\bibnamefont {Liu}}, \ and\ \bibinfo {author}
  {\bibfnamefont {S.-L.}\ \bibnamefont {Zhu}},\ }\href {\doibase
  10.1103/PhysRevD.91.094022} {\bibfield  {journal} {\bibinfo  {journal} {Phys.
  Rev. D}\ }\textbf {\bibinfo {volume} {91}},\ \bibinfo {pages} {094022}
  (\bibinfo {year} {2015}{\natexlab{b}})},\ \Eprint
  {http://arxiv.org/abs/1503.02597} {arXiv:1503.02597 [hep-ph]} \BibitemShut
  {NoStop}%
\bibitem [{\citenamefont {Gutsche}\ \emph {et~al.}(2017)\citenamefont
  {Gutsche}, \citenamefont {Ivanov}, \citenamefont {K{\"o}rner}, \citenamefont
  {Lyubovitskij},\ and\ \citenamefont {Xu}}]{Gutsche:2017twh}%
  \BibitemOpen
  \bibfield  {author} {\bibinfo {author} {\bibfnamefont {T.}~\bibnamefont
  {Gutsche}}, \bibinfo {author} {\bibfnamefont {M.~A.}\ \bibnamefont {Ivanov}},
  \bibinfo {author} {\bibfnamefont {J.~G.}\ \bibnamefont {K{\"o}rner}},
  \bibinfo {author} {\bibfnamefont {V.~E.}\ \bibnamefont {Lyubovitskij}}, \
  and\ \bibinfo {author} {\bibfnamefont {K.}~\bibnamefont {Xu}},\ }\href
  {\doibase 10.1103/PhysRevD.96.114004} {\bibfield  {journal} {\bibinfo
  {journal} {Phys. Rev. D}\ }\textbf {\bibinfo {volume} {96}},\ \bibinfo
  {pages} {114004} (\bibinfo {year} {2017})},\ \Eprint
  {http://arxiv.org/abs/1710.02357} {arXiv:1710.02357 [hep-ph]} \BibitemShut
  {NoStop}%
\bibitem [{\citenamefont {Sundu}\ \emph {et~al.}(2018)\citenamefont {Sundu},
  \citenamefont {Agaev},\ and\ \citenamefont {Azizi}}]{Sundu:2017xct}%
  \BibitemOpen
  \bibfield  {author} {\bibinfo {author} {\bibfnamefont {H.}~\bibnamefont
  {Sundu}}, \bibinfo {author} {\bibfnamefont {S.~S.}\ \bibnamefont {Agaev}}, \
  and\ \bibinfo {author} {\bibfnamefont {K.}~\bibnamefont {Azizi}},\ }\href
  {\doibase 10.1103/PhysRevD.97.054001} {\bibfield  {journal} {\bibinfo
  {journal} {Phys. Rev. D}\ }\textbf {\bibinfo {volume} {97}},\ \bibinfo
  {pages} {054001} (\bibinfo {year} {2018})},\ \Eprint
  {http://arxiv.org/abs/1711.05977} {arXiv:1711.05977 [hep-ph]} \BibitemShut
  {NoStop}%
\bibitem [{\citenamefont {Wu}\ \emph {et~al.}(2025)\citenamefont {Wu},
  \citenamefont {Yan}, \citenamefont {An},\ and\ \citenamefont
  {Deng}}]{Wu:2025mae}%
  \BibitemOpen
  \bibfield  {author} {\bibinfo {author} {\bibfnamefont {H.}~\bibnamefont
  {Wu}}, \bibinfo {author} {\bibfnamefont {M.-J.}\ \bibnamefont {Yan}},
  \bibinfo {author} {\bibfnamefont {C.-S.}\ \bibnamefont {An}}, \ and\ \bibinfo
  {author} {\bibfnamefont {C.-R.}\ \bibnamefont {Deng}},\ }\href {\doibase
  10.1103/cxs1-h9j1} {\bibfield  {journal} {\bibinfo  {journal} {Phys. Rev. D}\
  }\textbf {\bibinfo {volume} {112}},\ \bibinfo {pages} {076028} (\bibinfo
  {year} {2025})},\ \Eprint {http://arxiv.org/abs/2510.07836} {arXiv:2510.07836
  [hep-ph]} \BibitemShut {NoStop}%
\bibitem [{\citenamefont {Roca}\ and\ \citenamefont
  {Oset}(2012)}]{Roca:2012rx}%
  \BibitemOpen
  \bibfield  {author} {\bibinfo {author} {\bibfnamefont {L.}~\bibnamefont
  {Roca}}\ and\ \bibinfo {author} {\bibfnamefont {E.}~\bibnamefont {Oset}},\
  }\href {\doibase 10.1103/PhysRevD.85.054507} {\bibfield  {journal} {\bibinfo
  {journal} {Phys. Rev. D}\ }\textbf {\bibinfo {volume} {85}},\ \bibinfo
  {pages} {054507} (\bibinfo {year} {2012})},\ \Eprint
  {http://arxiv.org/abs/1201.0438} {arXiv:1201.0438 [hep-lat]} \BibitemShut
  {NoStop}%
\bibitem [{\citenamefont {Zhang}\ \emph {et~al.}(2017)\citenamefont {Zhang},
  \citenamefont {Xie},\ and\ \citenamefont {Chen}}]{Zhang:2016bmy}%
  \BibitemOpen
  \bibfield  {author} {\bibinfo {author} {\bibfnamefont {X.}~\bibnamefont
  {Zhang}}, \bibinfo {author} {\bibfnamefont {J.-J.}\ \bibnamefont {Xie}}, \
  and\ \bibinfo {author} {\bibfnamefont {X.}~\bibnamefont {Chen}},\ }\href
  {\doibase 10.1103/PhysRevD.95.056014} {\bibfield  {journal} {\bibinfo
  {journal} {Phys. Rev. D}\ }\textbf {\bibinfo {volume} {95}},\ \bibinfo
  {pages} {056014} (\bibinfo {year} {2017})},\ \Eprint
  {http://arxiv.org/abs/1612.02613} {arXiv:1612.02613 [hep-ph]} \BibitemShut
  {NoStop}%
\bibitem [{\citenamefont {Zhang}\ and\ \citenamefont
  {Xie}(2019)}]{Zhang:2018kdz}%
  \BibitemOpen
  \bibfield  {author} {\bibinfo {author} {\bibfnamefont {X.}~\bibnamefont
  {Zhang}}\ and\ \bibinfo {author} {\bibfnamefont {J.-J.}\ \bibnamefont
  {Xie}},\ }\href {\doibase 10.1088/1674-1137/43/6/064104} {\bibfield
  {journal} {\bibinfo  {journal} {Chin. Phys. C}\ }\textbf {\bibinfo {volume}
  {43}},\ \bibinfo {pages} {064104} (\bibinfo {year} {2019})},\ \Eprint
  {http://arxiv.org/abs/1812.04242} {arXiv:1812.04242 [hep-ph]} \BibitemShut
  {NoStop}%
\bibitem [{\citenamefont {Aghasyan}\ \emph {et~al.}(2018)\citenamefont
  {Aghasyan} \emph {et~al.}}]{COMPASS:2018uzl}%
  \BibitemOpen
  \bibfield  {author} {\bibinfo {author} {\bibfnamefont {M.}~\bibnamefont
  {Aghasyan}} \emph {et~al.} (\bibinfo {collaboration} {COMPASS}),\ }\href
  {\doibase 10.1103/PhysRevD.98.092003} {\bibfield  {journal} {\bibinfo
  {journal} {Phys. Rev. D}\ }\textbf {\bibinfo {volume} {98}},\ \bibinfo
  {pages} {092003} (\bibinfo {year} {2018})},\ \Eprint
  {http://arxiv.org/abs/1802.05913} {arXiv:1802.05913 [hep-ex]} \BibitemShut
  {NoStop}%
\bibitem [{\citenamefont {Adolph}\ \emph {et~al.}(2015)\citenamefont {Adolph}
  \emph {et~al.}}]{COMPASS:2015kdx}%
  \BibitemOpen
  \bibfield  {author} {\bibinfo {author} {\bibfnamefont {C.}~\bibnamefont
  {Adolph}} \emph {et~al.} (\bibinfo {collaboration} {COMPASS}),\ }\href
  {\doibase 10.1103/PhysRevLett.115.082001} {\bibfield  {journal} {\bibinfo
  {journal} {Phys. Rev. Lett.}\ }\textbf {\bibinfo {volume} {115}},\ \bibinfo
  {pages} {082001} (\bibinfo {year} {2015})},\ \Eprint
  {http://arxiv.org/abs/1501.05732} {arXiv:1501.05732 [hep-ex]} \BibitemShut
  {NoStop}%
\bibitem [{\citenamefont {Alexeev}\ \emph {et~al.}(2021)\citenamefont {Alexeev}
  \emph {et~al.}}]{COMPASS:2020yhb}%
  \BibitemOpen
  \bibfield  {author} {\bibinfo {author} {\bibfnamefont {G.~D.}\ \bibnamefont
  {Alexeev}} \emph {et~al.} (\bibinfo {collaboration} {COMPASS}),\ }\href
  {\doibase 10.1103/PhysRevLett.127.082501} {\bibfield  {journal} {\bibinfo
  {journal} {Phys. Rev. Lett.}\ }\textbf {\bibinfo {volume} {127}},\ \bibinfo
  {pages} {082501} (\bibinfo {year} {2021})},\ \Eprint
  {http://arxiv.org/abs/2006.05342} {arXiv:2006.05342 [hep-ph]} \BibitemShut
  {NoStop}%
\bibitem [{\citenamefont {Sakthivasan}\ \emph {et~al.}(2026)\citenamefont
  {Sakthivasan}, \citenamefont {Feng}, \citenamefont {D{\"o}ring},\ and\
  \citenamefont {Mai}}]{Sakthivasan:2026emy}%
  \BibitemOpen
  \bibfield  {author} {\bibinfo {author} {\bibfnamefont {A.~S.}\ \bibnamefont
  {Sakthivasan}}, \bibinfo {author} {\bibfnamefont {Y.}~\bibnamefont {Feng}},
  \bibinfo {author} {\bibfnamefont {M.}~\bibnamefont {D{\"o}ring}}, \ and\
  \bibinfo {author} {\bibfnamefont {M.}~\bibnamefont {Mai}},\ }\href {\doibase
  10.1007/JHEP10(2026)045} {\bibfield  {journal} {\bibinfo  {journal} {JHEP}\
  }\textbf {\bibinfo {volume} {10}},\ \bibinfo {pages} {045} (\bibinfo {year}
  {2026})},\ \Eprint {http://arxiv.org/abs/2606.24709} {arXiv:2606.24709
  [hep-ph]} \BibitemShut {NoStop}%
\bibitem [{\citenamefont {Guo}\ \emph {et~al.}(2020)\citenamefont {Guo},
  \citenamefont {Liu},\ and\ \citenamefont {Sakai}}]{Guo:2019twa}%
  \BibitemOpen
  \bibfield  {author} {\bibinfo {author} {\bibfnamefont {F.-K.}\ \bibnamefont
  {Guo}}, \bibinfo {author} {\bibfnamefont {X.-H.}\ \bibnamefont {Liu}}, \ and\
  \bibinfo {author} {\bibfnamefont {S.}~\bibnamefont {Sakai}},\ }\href
  {\doibase 10.1016/j.ppnp.2020.103757} {\bibfield  {journal} {\bibinfo
  {journal} {Prog. Part. Nucl. Phys.}\ }\textbf {\bibinfo {volume} {112}},\
  \bibinfo {pages} {103757} (\bibinfo {year} {2020})},\ \Eprint
  {http://arxiv.org/abs/1912.07030} {arXiv:1912.07030 [hep-ph]} \BibitemShut
  {NoStop}%
\bibitem [{\citenamefont {Guo}(2019)}]{Guo:2019qcn}%
  \BibitemOpen
  \bibfield  {author} {\bibinfo {author} {\bibfnamefont {F.-K.}\ \bibnamefont
  {Guo}},\ }\href {\doibase 10.1103/PhysRevLett.122.202002} {\bibfield
  {journal} {\bibinfo  {journal} {Phys. Rev. Lett.}\ }\textbf {\bibinfo
  {volume} {122}},\ \bibinfo {pages} {202002} (\bibinfo {year} {2019})},\
  \Eprint {http://arxiv.org/abs/1902.11221} {arXiv:1902.11221 [hep-ph]}
  \BibitemShut {NoStop}%
\bibitem [{\citenamefont {He}\ \emph {et~al.}(2021)\citenamefont {He},
  \citenamefont {Ingles}, \citenamefont {Braaten},\ and\ \citenamefont
  {Jiang}}]{He:2021ihy}%
  \BibitemOpen
  \bibfield  {author} {\bibinfo {author} {\bibfnamefont {L.}~\bibnamefont
  {He}}, \bibinfo {author} {\bibfnamefont {K.}~\bibnamefont {Ingles}}, \bibinfo
  {author} {\bibfnamefont {E.}~\bibnamefont {Braaten}}, \ and\ \bibinfo
  {author} {\bibfnamefont {J.}~\bibnamefont {Jiang}},\ }\href {\doibase
  10.22323/1.385.0027} {\bibfield  {journal} {\bibinfo  {journal} {PoS}\
  }\textbf {\bibinfo {volume} {CHARM2020}},\ \bibinfo {pages} {027} (\bibinfo
  {year} {2021})}\BibitemShut {NoStop}%
\bibitem [{\citenamefont {Yan}\ \emph {et~al.}(2022)\citenamefont {Yan},
  \citenamefont {Ge},\ and\ \citenamefont {Liu}}]{Yan:2022eiy}%
  \BibitemOpen
  \bibfield  {author} {\bibinfo {author} {\bibfnamefont {M.-J.}\ \bibnamefont
  {Yan}}, \bibinfo {author} {\bibfnamefont {Y.-H.}\ \bibnamefont {Ge}}, \ and\
  \bibinfo {author} {\bibfnamefont {X.-H.}\ \bibnamefont {Liu}},\ }\href
  {\doibase 10.1103/PhysRevD.106.114002} {\bibfield  {journal} {\bibinfo
  {journal} {Phys. Rev. D}\ }\textbf {\bibinfo {volume} {106}},\ \bibinfo
  {pages} {114002} (\bibinfo {year} {2022})},\ \Eprint
  {http://arxiv.org/abs/2208.03943} {arXiv:2208.03943 [hep-ph]} \BibitemShut
  {NoStop}%
\bibitem [{\citenamefont {Pilloni}\ \emph {et~al.}(2017)\citenamefont
  {Pilloni}, \citenamefont {Fernandez-Ramirez}, \citenamefont {Jackura},
  \citenamefont {Mathieu}, \citenamefont {Mikhasenko}, \citenamefont {Nys},\
  and\ \citenamefont {Szczepaniak}}]{Pilloni:2016obd}%
  \BibitemOpen
  \bibfield  {author} {\bibinfo {author} {\bibfnamefont {A.}~\bibnamefont
  {Pilloni}}, \bibinfo {author} {\bibfnamefont {C.}~\bibnamefont
  {Fernandez-Ramirez}}, \bibinfo {author} {\bibfnamefont {A.}~\bibnamefont
  {Jackura}}, \bibinfo {author} {\bibfnamefont {V.}~\bibnamefont {Mathieu}},
  \bibinfo {author} {\bibfnamefont {M.}~\bibnamefont {Mikhasenko}}, \bibinfo
  {author} {\bibfnamefont {J.}~\bibnamefont {Nys}}, \ and\ \bibinfo {author}
  {\bibfnamefont {A.~P.}\ \bibnamefont {Szczepaniak}} (\bibinfo {collaboration}
  {JPAC}),\ }\href {\doibase 10.1016/j.physletb.2017.06.030} {\bibfield
  {journal} {\bibinfo  {journal} {Phys. Lett. B}\ }\textbf {\bibinfo {volume}
  {772}},\ \bibinfo {pages} {200} (\bibinfo {year} {2017})},\ \Eprint
  {http://arxiv.org/abs/1612.06490} {arXiv:1612.06490 [hep-ph]} \BibitemShut
  {NoStop}%
\bibitem [{\citenamefont {Yang}\ \emph {et~al.}(2021)\citenamefont {Yang},
  \citenamefont {Cao}, \citenamefont {Guo}, \citenamefont {Nieves},\ and\
  \citenamefont {Valderrama}}]{Yang:2020nrt}%
  \BibitemOpen
  \bibfield  {author} {\bibinfo {author} {\bibfnamefont {Z.}~\bibnamefont
  {Yang}}, \bibinfo {author} {\bibfnamefont {X.}~\bibnamefont {Cao}}, \bibinfo
  {author} {\bibfnamefont {F.-K.}\ \bibnamefont {Guo}}, \bibinfo {author}
  {\bibfnamefont {J.}~\bibnamefont {Nieves}}, \ and\ \bibinfo {author}
  {\bibfnamefont {M.~P.}\ \bibnamefont {Valderrama}},\ }\href {\doibase
  10.1103/PhysRevD.103.074029} {\bibfield  {journal} {\bibinfo  {journal}
  {Phys. Rev. D}\ }\textbf {\bibinfo {volume} {103}},\ \bibinfo {pages}
  {074029} (\bibinfo {year} {2021})},\ \Eprint
  {http://arxiv.org/abs/2011.08725} {arXiv:2011.08725 [hep-ph]} \BibitemShut
  {NoStop}%
\bibitem [{\citenamefont {Guo}\ and\ \citenamefont
  {Oller}(2021)}]{Guo:2020vmu}%
  \BibitemOpen
  \bibfield  {author} {\bibinfo {author} {\bibfnamefont {Z.-H.}\ \bibnamefont
  {Guo}}\ and\ \bibinfo {author} {\bibfnamefont {J.~A.}\ \bibnamefont
  {Oller}},\ }\href {\doibase 10.1103/PhysRevD.103.054021} {\bibfield
  {journal} {\bibinfo  {journal} {Phys. Rev. D}\ }\textbf {\bibinfo {volume}
  {103}},\ \bibinfo {pages} {054021} (\bibinfo {year} {2021})},\ \Eprint
  {http://arxiv.org/abs/2012.11904} {arXiv:2012.11904 [hep-ph]} \BibitemShut
  {NoStop}%
\bibitem [{\citenamefont {Chen}(2024)}]{Chen:2023iee}%
  \BibitemOpen
  \bibfield  {author} {\bibinfo {author} {\bibfnamefont {K.}~\bibnamefont
  {Chen}},\ }\href {\doibase 10.1103/PhysRevD.109.034010} {\bibfield  {journal}
  {\bibinfo  {journal} {Phys. Rev. D}\ }\textbf {\bibinfo {volume} {109}},\
  \bibinfo {pages} {034010} (\bibinfo {year} {2024})},\ \Eprint
  {http://arxiv.org/abs/2310.16469} {arXiv:2310.16469 [hep-ph]} \BibitemShut
  {NoStop}%
\bibitem [{\citenamefont {Chen}\ \emph {et~al.}(2024)\citenamefont {Chen},
  \citenamefont {Du},\ and\ \citenamefont {Guo}}]{Chen:2023def}%
  \BibitemOpen
  \bibfield  {author} {\bibinfo {author} {\bibfnamefont {Y.-H.}\ \bibnamefont
  {Chen}}, \bibinfo {author} {\bibfnamefont {M.-L.}\ \bibnamefont {Du}}, \ and\
  \bibinfo {author} {\bibfnamefont {F.-K.}\ \bibnamefont {Guo}},\ }\href
  {\doibase 10.1007/s11433-023-2408-1} {\bibfield  {journal} {\bibinfo
  {journal} {Sci. China Phys. Mech. Astron.}\ }\textbf {\bibinfo {volume}
  {67}},\ \bibinfo {pages} {291011} (\bibinfo {year} {2024})},\ \Eprint
  {http://arxiv.org/abs/2310.15965} {arXiv:2310.15965 [hep-ph]} \BibitemShut
  {NoStop}%
\bibitem [{\citenamefont {Yu}\ \emph {et~al.}(2024)\citenamefont {Yu},
  \citenamefont {Wang}, \citenamefont {Wu},\ and\ \citenamefont
  {Yang}}]{Yu:2024sqv}%
  \BibitemOpen
  \bibfield  {author} {\bibinfo {author} {\bibfnamefont {K.}~\bibnamefont
  {Yu}}, \bibinfo {author} {\bibfnamefont {G.-J.}\ \bibnamefont {Wang}},
  \bibinfo {author} {\bibfnamefont {J.-J.}\ \bibnamefont {Wu}}, \ and\ \bibinfo
  {author} {\bibfnamefont {Z.}~\bibnamefont {Yang}},\ }\href {\doibase
  10.1103/PhysRevD.110.114029} {\bibfield  {journal} {\bibinfo  {journal}
  {Phys. Rev. D}\ }\textbf {\bibinfo {volume} {110}},\ \bibinfo {pages}
  {114029} (\bibinfo {year} {2024})},\ \Eprint
  {http://arxiv.org/abs/2409.10865} {arXiv:2409.10865 [hep-ph]} \BibitemShut
  {NoStop}%
\bibitem [{\citenamefont {Liu}\ \emph {et~al.}(2025)\citenamefont {Liu},
  \citenamefont {Lu}, \citenamefont {Liu},\ and\ \citenamefont
  {Geng}}]{Liu:2024nac}%
  \BibitemOpen
  \bibfield  {author} {\bibinfo {author} {\bibfnamefont {Z.-W.}\ \bibnamefont
  {Liu}}, \bibinfo {author} {\bibfnamefont {J.-X.}\ \bibnamefont {Lu}},
  \bibinfo {author} {\bibfnamefont {M.-Z.}\ \bibnamefont {Liu}}, \ and\
  \bibinfo {author} {\bibfnamefont {L.-S.}\ \bibnamefont {Geng}},\ }\href
  {\doibase 10.1016/j.scib.2025.09.022} {\bibfield  {journal} {\bibinfo
  {journal} {Sci. Bull.}\ }\textbf {\bibinfo {volume} {70}},\ \bibinfo {pages}
  {3515} (\bibinfo {year} {2025})},\ \Eprint {http://arxiv.org/abs/2404.18607}
  {arXiv:2404.18607 [hep-ph]} \BibitemShut {NoStop}%
\bibitem [{\citenamefont {Liu}\ \emph {et~al.}(2024)\citenamefont {Liu},
  \citenamefont {Ling},\ and\ \citenamefont {Geng}}]{Liu:2024ziu}%
  \BibitemOpen
  \bibfield  {author} {\bibinfo {author} {\bibfnamefont {M.-Z.}\ \bibnamefont
  {Liu}}, \bibinfo {author} {\bibfnamefont {X.-Z.}\ \bibnamefont {Ling}}, \
  and\ \bibinfo {author} {\bibfnamefont {L.-S.}\ \bibnamefont {Geng}},\ }\href
  {\doibase 10.1103/PhysRevD.110.054035} {\bibfield  {journal} {\bibinfo
  {journal} {Phys. Rev. D}\ }\textbf {\bibinfo {volume} {110}},\ \bibinfo
  {pages} {054035} (\bibinfo {year} {2024})},\ \Eprint
  {http://arxiv.org/abs/2404.07681} {arXiv:2404.07681 [hep-ph]} \BibitemShut
  {NoStop}%
\bibitem [{\citenamefont {Chen}\ \emph {et~al.}(2026)\citenamefont {Chen},
  \citenamefont {Du},\ and\ \citenamefont {Guo}}]{Chen:2026fnz}%
  \BibitemOpen
  \bibfield  {author} {\bibinfo {author} {\bibfnamefont {Y.-H.}\ \bibnamefont
  {Chen}}, \bibinfo {author} {\bibfnamefont {M.-L.}\ \bibnamefont {Du}}, \ and\
  \bibinfo {author} {\bibfnamefont {F.-K.}\ \bibnamefont {Guo}},\ }\href@noop
  {} {\  (\bibinfo {year} {2026})},\ \Eprint {http://arxiv.org/abs/2604.25607}
  {arXiv:2604.25607 [hep-ph]} \BibitemShut {NoStop}%
\bibitem [{\citenamefont {Shi}\ \emph {et~al.}(2026)\citenamefont {Shi},
  \citenamefont {Albaladejo}, \citenamefont {Guo},\ and\ \citenamefont
  {Nieves}}]{Shi:2026hwn}%
  \BibitemOpen
  \bibfield  {author} {\bibinfo {author} {\bibfnamefont {P.-P.}\ \bibnamefont
  {Shi}}, \bibinfo {author} {\bibfnamefont {M.}~\bibnamefont {Albaladejo}},
  \bibinfo {author} {\bibfnamefont {F.-K.}\ \bibnamefont {Guo}}, \ and\
  \bibinfo {author} {\bibfnamefont {J.}~\bibnamefont {Nieves}},\ }\href@noop {}
  {\  (\bibinfo {year} {2026})},\ \Eprint {http://arxiv.org/abs/2608.01237}
  {arXiv:2608.01237 [hep-ph]} \BibitemShut {NoStop}%
\bibitem [{\citenamefont {Tan}\ \emph {et~al.}(2026)\citenamefont {Tan},
  \citenamefont {Yan}, \citenamefont {An}, \citenamefont {Deng},\ and\
  \citenamefont {Liu}}]{Tan:2026xdw}%
  \BibitemOpen
  \bibfield  {author} {\bibinfo {author} {\bibfnamefont {Q.-L.}\ \bibnamefont
  {Tan}}, \bibinfo {author} {\bibfnamefont {M.-J.}\ \bibnamefont {Yan}},
  \bibinfo {author} {\bibfnamefont {C.-S.}\ \bibnamefont {An}}, \bibinfo
  {author} {\bibfnamefont {C.-R.}\ \bibnamefont {Deng}}, \ and\ \bibinfo
  {author} {\bibfnamefont {X.-H.}\ \bibnamefont {Liu}},\ }\href@noop {} {\
  (\bibinfo {year} {2026})},\ \Eprint {http://arxiv.org/abs/2611.15158}
  {arXiv:2611.15158 [hep-ph]} \BibitemShut {NoStop}%
\bibitem [{\citenamefont {Peng}\ \emph {et~al.}(2023)\citenamefont {Peng},
  \citenamefont {Yan},\ and\ \citenamefont {Pavon~Valderrama}}]{Peng:2023lfw}%
  \BibitemOpen
  \bibfield  {author} {\bibinfo {author} {\bibfnamefont {F.-Z.}\ \bibnamefont
  {Peng}}, \bibinfo {author} {\bibfnamefont {M.-J.}\ \bibnamefont {Yan}}, \
  and\ \bibinfo {author} {\bibfnamefont {M.}~\bibnamefont {Pavon~Valderrama}},\
  }\href {\doibase 10.1103/PhysRevD.108.114001} {\bibfield  {journal} {\bibinfo
   {journal} {Phys. Rev. D}\ }\textbf {\bibinfo {volume} {108}},\ \bibinfo
  {pages} {114001} (\bibinfo {year} {2023})},\ \Eprint
  {http://arxiv.org/abs/2304.13515} {arXiv:2304.13515 [hep-ph]} \BibitemShut
  {NoStop}%
\bibitem [{\citenamefont {Zhang}\ \emph {et~al.}(2024)\citenamefont {Zhang},
  \citenamefont {Ji}, \citenamefont {Dong}, \citenamefont {Guo}, \citenamefont
  {Hanhart}, \citenamefont {Mei{\ss}ner},\ and\ \citenamefont
  {Rusetsky}}]{Zhang:2024fxy}%
  \BibitemOpen
  \bibfield  {author} {\bibinfo {author} {\bibfnamefont {Z.-H.}\ \bibnamefont
  {Zhang}}, \bibinfo {author} {\bibfnamefont {T.}~\bibnamefont {Ji}}, \bibinfo
  {author} {\bibfnamefont {X.-K.}\ \bibnamefont {Dong}}, \bibinfo {author}
  {\bibfnamefont {F.-K.}\ \bibnamefont {Guo}}, \bibinfo {author} {\bibfnamefont
  {C.}~\bibnamefont {Hanhart}}, \bibinfo {author} {\bibfnamefont {U.-G.}\
  \bibnamefont {Mei{\ss}ner}}, \ and\ \bibinfo {author} {\bibfnamefont
  {A.}~\bibnamefont {Rusetsky}},\ }\href {\doibase 10.1007/JHEP08(2024)130}
  {\bibfield  {journal} {\bibinfo  {journal} {JHEP}\ }\textbf {\bibinfo
  {volume} {08}},\ \bibinfo {pages} {130} (\bibinfo {year} {2024})},\ \Eprint
  {http://arxiv.org/abs/2404.11215} {arXiv:2404.11215 [hep-ph]} \BibitemShut
  {NoStop}%
\bibitem [{\citenamefont {Ji}\ \emph {et~al.}(2026)\citenamefont {Ji},
  \citenamefont {Dong}, \citenamefont {Guo}, \citenamefont {Hanhart},\ and\
  \citenamefont {Mei{\ss}ner}}]{Ji:2025hjw}%
  \BibitemOpen
  \bibfield  {author} {\bibinfo {author} {\bibfnamefont {T.}~\bibnamefont
  {Ji}}, \bibinfo {author} {\bibfnamefont {X.-K.}\ \bibnamefont {Dong}},
  \bibinfo {author} {\bibfnamefont {F.-K.}\ \bibnamefont {Guo}}, \bibinfo
  {author} {\bibfnamefont {C.}~\bibnamefont {Hanhart}}, \ and\ \bibinfo
  {author} {\bibfnamefont {U.-G.}\ \bibnamefont {Mei{\ss}ner}},\ }\href
  {\doibase 10.1016/j.scib.2026.07.071} {\bibfield  {journal} {\bibinfo
  {journal} {Sci. Bull.}\ }\textbf {\bibinfo {volume} {71}},\ \bibinfo {pages}
  {4416} (\bibinfo {year} {2026})},\ \Eprint {http://arxiv.org/abs/2502.04458}
  {arXiv:2502.04458 [hep-ph]} \BibitemShut {NoStop}%
\bibitem [{\citenamefont {Nakamura}(2026)}]{Nakamura:2026xax}%
  \BibitemOpen
  \bibfield  {author} {\bibinfo {author} {\bibfnamefont {S.~X.}\ \bibnamefont
  {Nakamura}},\ }\href {\doibase 10.1103/rr8b-j4nw} {\bibfield  {journal}
  {\bibinfo  {journal} {Phys. Rev. D}\ }\textbf {\bibinfo {volume} {113}},\
  \bibinfo {pages} {114031} (\bibinfo {year} {2026})},\ \Eprint
  {http://arxiv.org/abs/2602.19165} {arXiv:2602.19165 [hep-ph]} \BibitemShut
  {NoStop}%
\bibitem [{\citenamefont {Germani}\ and\ \citenamefont
  {Grinstein}(2026)}]{Germani:2026yhe}%
  \BibitemOpen
  \bibfield  {author} {\bibinfo {author} {\bibfnamefont {D.}~\bibnamefont
  {Germani}}\ and\ \bibinfo {author} {\bibfnamefont {B.}~\bibnamefont
  {Grinstein}},\ }\href@noop {} {\  (\bibinfo {year} {2026})},\ \Eprint
  {http://arxiv.org/abs/2606.00215} {arXiv:2606.00215 [hep-ph]} \BibitemShut
  {NoStop}%
\bibitem [{\citenamefont {Dong}\ \emph {et~al.}(2027)\citenamefont {Dong},
  \citenamefont {Guo}, \citenamefont {Hanhart}, \citenamefont {Ji},\ and\
  \citenamefont {Mei{\ss}ner}}]{Dong:2026qbr}%
  \BibitemOpen
  \bibfield  {author} {\bibinfo {author} {\bibfnamefont {X.-K.}\ \bibnamefont
  {Dong}}, \bibinfo {author} {\bibfnamefont {F.-K.}\ \bibnamefont {Guo}},
  \bibinfo {author} {\bibfnamefont {C.}~\bibnamefont {Hanhart}}, \bibinfo
  {author} {\bibfnamefont {T.}~\bibnamefont {Ji}}, \ and\ \bibinfo {author}
  {\bibfnamefont {U.-G.}\ \bibnamefont {Mei{\ss}ner}},\ }\href {\doibase
  10.1016/j.physletb.2026.141181} {\bibfield  {journal} {\bibinfo  {journal}
  {Phys. Lett. B}\ }\textbf {\bibinfo {volume} {884}},\ \bibinfo {pages}
  {141181} (\bibinfo {year} {2027})},\ \Eprint
  {http://arxiv.org/abs/2608.16266} {arXiv:2608.16266 [hep-ph]} \BibitemShut
  {NoStop}%
\bibitem [{\citenamefont {Wang}(2026)}]{Wang:2026wai}%
  \BibitemOpen
  \bibfield  {author} {\bibinfo {author} {\bibfnamefont {J.-Z.}\ \bibnamefont
  {Wang}},\ }\href@noop {} {\  (\bibinfo {year} {2026})},\ \Eprint
  {http://arxiv.org/abs/2608.18705} {arXiv:2608.18705 [hep-ph]} \BibitemShut
  {NoStop}%
\bibitem [{\citenamefont {Mikhasenko}\ \emph {et~al.}(2015)\citenamefont
  {Mikhasenko}, \citenamefont {Ketzer},\ and\ \citenamefont
  {Sarantsev}}]{Mikhasenko:2015oxp}%
  \BibitemOpen
  \bibfield  {author} {\bibinfo {author} {\bibfnamefont {M.}~\bibnamefont
  {Mikhasenko}}, \bibinfo {author} {\bibfnamefont {B.}~\bibnamefont {Ketzer}},
  \ and\ \bibinfo {author} {\bibfnamefont {A.}~\bibnamefont {Sarantsev}},\
  }\href {\doibase 10.1103/PhysRevD.91.094015} {\bibfield  {journal} {\bibinfo
  {journal} {Phys. Rev. D}\ }\textbf {\bibinfo {volume} {91}},\ \bibinfo
  {pages} {094015} (\bibinfo {year} {2015})},\ \Eprint
  {http://arxiv.org/abs/1501.07023} {arXiv:1501.07023 [hep-ph]} \BibitemShut
  {NoStop}%
\bibitem [{\citenamefont {Aceti}\ \emph {et~al.}(2016)\citenamefont {Aceti},
  \citenamefont {Dai},\ and\ \citenamefont {Oset}}]{Aceti:2016yeb}%
  \BibitemOpen
  \bibfield  {author} {\bibinfo {author} {\bibfnamefont {F.}~\bibnamefont
  {Aceti}}, \bibinfo {author} {\bibfnamefont {L.~R.}\ \bibnamefont {Dai}}, \
  and\ \bibinfo {author} {\bibfnamefont {E.}~\bibnamefont {Oset}},\ }\href
  {\doibase 10.1103/PhysRevD.94.096015} {\bibfield  {journal} {\bibinfo
  {journal} {Phys. Rev. D}\ }\textbf {\bibinfo {volume} {94}},\ \bibinfo
  {pages} {096015} (\bibinfo {year} {2016})},\ \Eprint
  {http://arxiv.org/abs/1606.06893} {arXiv:1606.06893 [hep-ph]} \BibitemShut
  {NoStop}%
\bibitem [{\citenamefont {Lu}\ \emph {et~al.}(2023)\citenamefont {Lu},
  \citenamefont {Geng}, \citenamefont {Doering},\ and\ \citenamefont
  {Mai}}]{Lu:2022hwm}%
  \BibitemOpen
  \bibfield  {author} {\bibinfo {author} {\bibfnamefont {J.-X.}\ \bibnamefont
  {Lu}}, \bibinfo {author} {\bibfnamefont {L.-S.}\ \bibnamefont {Geng}},
  \bibinfo {author} {\bibfnamefont {M.}~\bibnamefont {Doering}}, \ and\
  \bibinfo {author} {\bibfnamefont {M.}~\bibnamefont {Mai}},\ }\href {\doibase
  10.1103/PhysRevLett.130.071902} {\bibfield  {journal} {\bibinfo  {journal}
  {Phys. Rev. Lett.}\ }\textbf {\bibinfo {volume} {130}},\ \bibinfo {pages}
  {071902} (\bibinfo {year} {2023})},\ \Eprint
  {http://arxiv.org/abs/2209.02471} {arXiv:2209.02471 [hep-ph]} \BibitemShut
  {NoStop}%
\bibitem [{\citenamefont {Lyu}\ \emph {et~al.}(2024)\citenamefont {Lyu},
  \citenamefont {Zhang}, \citenamefont {Wang}, \citenamefont {Wu},
  \citenamefont {Wang}, \citenamefont {Geng},\ and\ \citenamefont
  {Xie}}]{Lyu:2024qgc}%
  \BibitemOpen
  \bibfield  {author} {\bibinfo {author} {\bibfnamefont {W.-T.}\ \bibnamefont
  {Lyu}}, \bibinfo {author} {\bibfnamefont {S.-C.}\ \bibnamefont {Zhang}},
  \bibinfo {author} {\bibfnamefont {G.-Y.}\ \bibnamefont {Wang}}, \bibinfo
  {author} {\bibfnamefont {J.-J.}\ \bibnamefont {Wu}}, \bibinfo {author}
  {\bibfnamefont {E.}~\bibnamefont {Wang}}, \bibinfo {author} {\bibfnamefont
  {L.-S.}\ \bibnamefont {Geng}}, \ and\ \bibinfo {author} {\bibfnamefont
  {J.-J.}\ \bibnamefont {Xie}},\ }\href {\doibase 10.1103/PhysRevD.110.054020}
  {\bibfield  {journal} {\bibinfo  {journal} {Phys. Rev. D}\ }\textbf {\bibinfo
  {volume} {110}},\ \bibinfo {pages} {054020} (\bibinfo {year} {2024})},\
  \Eprint {http://arxiv.org/abs/2405.09226} {arXiv:2405.09226 [hep-ph]}
  \BibitemShut {NoStop}%
\bibitem [{\citenamefont {Li}\ \emph {et~al.}(2025)\citenamefont {Li},
  \citenamefont {Lyu}, \citenamefont {Wang}, \citenamefont {Li}, \citenamefont
  {Yan},\ and\ \citenamefont {Wang}}]{Li:2025exm}%
  \BibitemOpen
  \bibfield  {author} {\bibinfo {author} {\bibfnamefont {Y.}~\bibnamefont
  {Li}}, \bibinfo {author} {\bibfnamefont {W.-T.}\ \bibnamefont {Lyu}},
  \bibinfo {author} {\bibfnamefont {G.-Y.}\ \bibnamefont {Wang}}, \bibinfo
  {author} {\bibfnamefont {L.}~\bibnamefont {Li}}, \bibinfo {author}
  {\bibfnamefont {W.-C.}\ \bibnamefont {Yan}}, \ and\ \bibinfo {author}
  {\bibfnamefont {E.}~\bibnamefont {Wang}},\ }\href {\doibase
  10.1103/PhysRevD.111.054011} {\bibfield  {journal} {\bibinfo  {journal}
  {Phys. Rev. D}\ }\textbf {\bibinfo {volume} {111}},\ \bibinfo {pages}
  {054011} (\bibinfo {year} {2025})},\ \Eprint
  {http://arxiv.org/abs/2501.14385} {arXiv:2501.14385 [hep-ph]} \BibitemShut
  {NoStop}%
\bibitem [{\citenamefont {Lyu}\ \emph {et~al.}(2026{\natexlab{a}})\citenamefont
  {Lyu}, \citenamefont {Oset}, \citenamefont {Li},\ and\ \citenamefont
  {Wang}}]{Lyu:2026ums}%
  \BibitemOpen
  \bibfield  {author} {\bibinfo {author} {\bibfnamefont {W.-T.}\ \bibnamefont
  {Lyu}}, \bibinfo {author} {\bibfnamefont {E.}~\bibnamefont {Oset}}, \bibinfo
  {author} {\bibfnamefont {D.-M.}\ \bibnamefont {Li}}, \ and\ \bibinfo {author}
  {\bibfnamefont {E.}~\bibnamefont {Wang}},\ }\href {\doibase
  10.1140/epjc/s10052-026-16496-0} {\bibfield  {journal} {\bibinfo  {journal}
  {Eur. Phys. J. C}\ }\textbf {\bibinfo {volume} {86}},\ \bibinfo {pages}
  {1235} (\bibinfo {year} {2026}{\natexlab{a}})},\ \Eprint
  {http://arxiv.org/abs/2607.02485} {arXiv:2607.02485 [hep-ph]} \BibitemShut
  {NoStop}%
\bibitem [{\citenamefont {Lyu}\ \emph {et~al.}(2026{\natexlab{b}})\citenamefont
  {Lyu}, \citenamefont {Liu}, \citenamefont {Wu}, \citenamefont {Li},\ and\
  \citenamefont {Wang}}]{Lyu:2026ack}%
  \BibitemOpen
  \bibfield  {author} {\bibinfo {author} {\bibfnamefont {W.-T.}\ \bibnamefont
  {Lyu}}, \bibinfo {author} {\bibfnamefont {S.-W.}\ \bibnamefont {Liu}},
  \bibinfo {author} {\bibfnamefont {J.-J.}\ \bibnamefont {Wu}}, \bibinfo
  {author} {\bibfnamefont {D.-M.}\ \bibnamefont {Li}}, \ and\ \bibinfo {author}
  {\bibfnamefont {E.}~\bibnamefont {Wang}},\ }\href {\doibase
  10.1088/0256-307X/43/10/100201} {\bibfield  {journal} {\bibinfo  {journal}
  {Chin. Phys. Lett.}\ }\textbf {\bibinfo {volume} {43}},\ \bibinfo {pages}
  {100201} (\bibinfo {year} {2026}{\natexlab{b}})},\ \Eprint
  {http://arxiv.org/abs/2606.04690} {arXiv:2606.04690 [hep-ph]} \BibitemShut
  {NoStop}%
\bibitem [{\citenamefont {Zhang}\ \emph {et~al.}(2026)\citenamefont {Zhang},
  \citenamefont {Lyu}, \citenamefont {Wang}, \citenamefont {Ma},\ and\
  \citenamefont {Wang}}]{Zhang:2026igc}%
  \BibitemOpen
  \bibfield  {author} {\bibinfo {author} {\bibfnamefont {S.-C.}\ \bibnamefont
  {Zhang}}, \bibinfo {author} {\bibfnamefont {W.-T.}\ \bibnamefont {Lyu}},
  \bibinfo {author} {\bibfnamefont {G.-Y.}\ \bibnamefont {Wang}}, \bibinfo
  {author} {\bibfnamefont {B.-Q.}\ \bibnamefont {Ma}}, \ and\ \bibinfo {author}
  {\bibfnamefont {E.}~\bibnamefont {Wang}},\ }\href {\doibase
  10.1088/0256-307X/43/5/050203} {\bibfield  {journal} {\bibinfo  {journal}
  {Chin. Phys. Lett.}\ }\textbf {\bibinfo {volume} {43}},\ \bibinfo {pages}
  {050203} (\bibinfo {year} {2026})},\ \Eprint
  {http://arxiv.org/abs/2601.12778} {arXiv:2601.12778 [hep-ph]} \BibitemShut
  {NoStop}%
\bibitem [{\citenamefont {Li}\ \emph {et~al.}(2024)\citenamefont {Li},
  \citenamefont {Xiao}, \citenamefont {Liang}, \citenamefont {Wu},
  \citenamefont {Wang},\ and\ \citenamefont {Oset}}]{Li:2024tvo}%
  \BibitemOpen
  \bibfield  {author} {\bibinfo {author} {\bibfnamefont {H.-P.}\ \bibnamefont
  {Li}}, \bibinfo {author} {\bibfnamefont {C.-W.}\ \bibnamefont {Xiao}},
  \bibinfo {author} {\bibfnamefont {W.-H.}\ \bibnamefont {Liang}}, \bibinfo
  {author} {\bibfnamefont {J.-J.}\ \bibnamefont {Wu}}, \bibinfo {author}
  {\bibfnamefont {E.}~\bibnamefont {Wang}}, \ and\ \bibinfo {author}
  {\bibfnamefont {E.}~\bibnamefont {Oset}},\ }\href {\doibase
  10.1103/PhysRevD.110.114018} {\bibfield  {journal} {\bibinfo  {journal}
  {Phys. Rev. D}\ }\textbf {\bibinfo {volume} {110}},\ \bibinfo {pages}
  {114018} (\bibinfo {year} {2024})},\ \Eprint
  {http://arxiv.org/abs/2409.05787} {arXiv:2409.05787 [hep-ph]} \BibitemShut
  {NoStop}%
\bibitem [{\citenamefont {Wang}\ \emph {et~al.}(2024)\citenamefont {Wang},
  \citenamefont {Geng}, \citenamefont {Wu}, \citenamefont {Xie},\ and\
  \citenamefont {Zou}}]{Wang:2024jyk}%
  \BibitemOpen
  \bibfield  {author} {\bibinfo {author} {\bibfnamefont {E.}~\bibnamefont
  {Wang}}, \bibinfo {author} {\bibfnamefont {L.-S.}\ \bibnamefont {Geng}},
  \bibinfo {author} {\bibfnamefont {J.-J.}\ \bibnamefont {Wu}}, \bibinfo
  {author} {\bibfnamefont {J.-J.}\ \bibnamefont {Xie}}, \ and\ \bibinfo
  {author} {\bibfnamefont {B.-S.}\ \bibnamefont {Zou}},\ }\href {\doibase
  10.1088/0256-307X/41/10/101401} {\bibfield  {journal} {\bibinfo  {journal}
  {Chin. Phys. Lett.}\ }\textbf {\bibinfo {volume} {41}},\ \bibinfo {pages}
  {101401} (\bibinfo {year} {2024})},\ \Eprint
  {http://arxiv.org/abs/2406.07839} {arXiv:2406.07839 [hep-ph]} \BibitemShut
  {NoStop}%
\bibitem [{\citenamefont {Yan}\ \emph {et~al.}(2023)\citenamefont {Yan},
  \citenamefont {Dias}, \citenamefont {Guevara}, \citenamefont {Guo},\ and\
  \citenamefont {Zou}}]{Yan:2023vbh}%
  \BibitemOpen
  \bibfield  {author} {\bibinfo {author} {\bibfnamefont {M.-J.}\ \bibnamefont
  {Yan}}, \bibinfo {author} {\bibfnamefont {J.~M.}\ \bibnamefont {Dias}},
  \bibinfo {author} {\bibfnamefont {A.}~\bibnamefont {Guevara}}, \bibinfo
  {author} {\bibfnamefont {F.-K.}\ \bibnamefont {Guo}}, \ and\ \bibinfo
  {author} {\bibfnamefont {B.-S.}\ \bibnamefont {Zou}},\ }\href {\doibase
  10.3390/universe9020109} {\bibfield  {journal} {\bibinfo  {journal}
  {Universe}\ }\textbf {\bibinfo {volume} {9}},\ \bibinfo {pages} {109}
  (\bibinfo {year} {2023})},\ \Eprint {http://arxiv.org/abs/2301.04432}
  {arXiv:2301.04432 [hep-ph]} \BibitemShut {NoStop}%
\bibitem [{\citenamefont {Yan}\ \emph {et~al.}(2025)\citenamefont {Yan},
  \citenamefont {An},\ and\ \citenamefont {Deng}}]{Yan:2025bez}%
  \BibitemOpen
  \bibfield  {author} {\bibinfo {author} {\bibfnamefont {M.-J.}\ \bibnamefont
  {Yan}}, \bibinfo {author} {\bibfnamefont {C.-S.}\ \bibnamefont {An}}, \ and\
  \bibinfo {author} {\bibfnamefont {C.-R.}\ \bibnamefont {Deng}},\ }\href@noop
  {} {\  (\bibinfo {year} {2025})},\ \Eprint {http://arxiv.org/abs/2512.02655}
  {arXiv:2512.02655 [hep-ph]} \BibitemShut {NoStop}%
\bibitem [{\citenamefont {Nozar}\ \emph {et~al.}(2009)\citenamefont {Nozar}
  \emph {et~al.}}]{CLAS:2008zko}%
  \BibitemOpen
  \bibfield  {author} {\bibinfo {author} {\bibfnamefont {M.}~\bibnamefont
  {Nozar}} \emph {et~al.} (\bibinfo {collaboration} {CLAS}),\ }\href {\doibase
  10.1103/PhysRevLett.102.102002} {\bibfield  {journal} {\bibinfo  {journal}
  {Phys. Rev. Lett.}\ }\textbf {\bibinfo {volume} {102}},\ \bibinfo {pages}
  {102002} (\bibinfo {year} {2009})},\ \Eprint {http://arxiv.org/abs/0805.4438}
  {arXiv:0805.4438 [hep-ex]} \BibitemShut {NoStop}%
\bibitem [{\citenamefont {Dai}\ \emph {et~al.}(2015)\citenamefont {Dai},
  \citenamefont {Kang}, \citenamefont {Prokudin},\ and\ \citenamefont
  {Vitev}}]{Dai:2014ala}%
  \BibitemOpen
  \bibfield  {author} {\bibinfo {author} {\bibfnamefont {L.-Y.}\ \bibnamefont
  {Dai}}, \bibinfo {author} {\bibfnamefont {Z.-B.}\ \bibnamefont {Kang}},
  \bibinfo {author} {\bibfnamefont {A.}~\bibnamefont {Prokudin}}, \ and\
  \bibinfo {author} {\bibfnamefont {I.}~\bibnamefont {Vitev}},\ }\href
  {\doibase 10.1103/PhysRevD.92.114024} {\bibfield  {journal} {\bibinfo
  {journal} {Phys. Rev. D}\ }\textbf {\bibinfo {volume} {92}},\ \bibinfo
  {pages} {114024} (\bibinfo {year} {2015})},\ \Eprint
  {http://arxiv.org/abs/1409.5851} {arXiv:1409.5851 [hep-ph]} \BibitemShut
  {NoStop}%
\bibitem [{\citenamefont {Yan}(2026)}]{Yan:2026zvw}%
  \BibitemOpen
  \bibfield  {author} {\bibinfo {author} {\bibfnamefont {M.-J.}\ \bibnamefont
  {Yan}},\ }\href {\doibase 10.1103/1p1p-ysfd} {\bibfield  {journal} {\bibinfo
  {journal} {Phys. Rev. D}\ }\textbf {\bibinfo {volume} {113}},\ \bibinfo
  {pages} {094012} (\bibinfo {year} {2026})},\ \Eprint
  {http://arxiv.org/abs/2602.17125} {arXiv:2602.17125 [hep-ph]} \BibitemShut
  {NoStop}%
\bibitem [{\citenamefont {Frabetti}\ \emph {et~al.}(2004)\citenamefont
  {Frabetti} \emph {et~al.}}]{Frabetti:2003pw}%
  \BibitemOpen
  \bibfield  {author} {\bibinfo {author} {\bibfnamefont {P.~L.}\ \bibnamefont
  {Frabetti}} \emph {et~al.},\ }\href {\doibase 10.1016/j.physletb.2003.10.071}
  {\bibfield  {journal} {\bibinfo  {journal} {Phys. Lett. B}\ }\textbf
  {\bibinfo {volume} {578}},\ \bibinfo {pages} {290} (\bibinfo {year}
  {2004})},\ \Eprint {http://arxiv.org/abs/hep-ex/0310041}
  {arXiv:hep-ex/0310041} \BibitemShut {NoStop}%
\bibitem [{\citenamefont {Rosner}(2006)}]{Rosner:2006vc}%
  \BibitemOpen
  \bibfield  {author} {\bibinfo {author} {\bibfnamefont {J.~L.}\ \bibnamefont
  {Rosner}},\ }\href {\doibase 10.1103/PhysRevD.74.076006} {\bibfield
  {journal} {\bibinfo  {journal} {Phys. Rev. D}\ }\textbf {\bibinfo {volume}
  {74}},\ \bibinfo {pages} {076006} (\bibinfo {year} {2006})},\ \Eprint
  {http://arxiv.org/abs/hep-ph/0608102} {arXiv:hep-ph/0608102} \BibitemShut
  {NoStop}%
\bibitem [{\citenamefont {Baru}\ \emph {et~al.}(2024)\citenamefont {Baru},
  \citenamefont {Guo}, \citenamefont {Hanhart},\ and\ \citenamefont
  {Nefediev}}]{Baru:2024ptl}%
  \BibitemOpen
  \bibfield  {author} {\bibinfo {author} {\bibfnamefont {V.}~\bibnamefont
  {Baru}}, \bibinfo {author} {\bibfnamefont {F.-K.}\ \bibnamefont {Guo}},
  \bibinfo {author} {\bibfnamefont {C.}~\bibnamefont {Hanhart}}, \ and\
  \bibinfo {author} {\bibfnamefont {A.}~\bibnamefont {Nefediev}},\ }\href@noop
  {} {\  (\bibinfo {year} {2024})},\ \Eprint {http://arxiv.org/abs/2404.12003}
  {arXiv:2404.12003 [hep-ph]} \BibitemShut {NoStop}%
\bibitem [{\citenamefont {Mai}\ \emph {et~al.}(2021)\citenamefont {Mai},
  \citenamefont {Alexandru}, \citenamefont {Brett}, \citenamefont {Culver},
  \citenamefont {D{\"o}ring}, \citenamefont {Lee},\ and\ \citenamefont
  {Sadasivan}}]{Mai:2021nul}%
  \BibitemOpen
  \bibfield  {author} {\bibinfo {author} {\bibfnamefont {M.}~\bibnamefont
  {Mai}}, \bibinfo {author} {\bibfnamefont {A.}~\bibnamefont {Alexandru}},
  \bibinfo {author} {\bibfnamefont {R.}~\bibnamefont {Brett}}, \bibinfo
  {author} {\bibfnamefont {C.}~\bibnamefont {Culver}}, \bibinfo {author}
  {\bibfnamefont {M.}~\bibnamefont {D{\"o}ring}}, \bibinfo {author}
  {\bibfnamefont {F.~X.}\ \bibnamefont {Lee}}, \ and\ \bibinfo {author}
  {\bibfnamefont {D.}~\bibnamefont {Sadasivan}} (\bibinfo {collaboration}
  {GWQCD}),\ }\href {\doibase 10.1103/PhysRevLett.127.222001} {\bibfield
  {journal} {\bibinfo  {journal} {Phys. Rev. Lett.}\ }\textbf {\bibinfo
  {volume} {127}},\ \bibinfo {pages} {222001} (\bibinfo {year} {2021})},\
  \Eprint {http://arxiv.org/abs/2107.03973} {arXiv:2107.03973 [hep-lat]}
  \BibitemShut {NoStop}%
\bibitem [{\citenamefont {Dong}\ \emph {et~al.}(2021)\citenamefont {Dong},
  \citenamefont {Guo},\ and\ \citenamefont {Zou}}]{Dong:2020hxe}%
  \BibitemOpen
  \bibfield  {author} {\bibinfo {author} {\bibfnamefont {X.-K.}\ \bibnamefont
  {Dong}}, \bibinfo {author} {\bibfnamefont {F.-K.}\ \bibnamefont {Guo}}, \
  and\ \bibinfo {author} {\bibfnamefont {B.-S.}\ \bibnamefont {Zou}},\ }\href
  {\doibase 10.1103/PhysRevLett.126.152001} {\bibfield  {journal} {\bibinfo
  {journal} {Phys. Rev. Lett.}\ }\textbf {\bibinfo {volume} {126}},\ \bibinfo
  {pages} {152001} (\bibinfo {year} {2021})},\ \Eprint
  {http://arxiv.org/abs/2011.14517} {arXiv:2011.14517 [hep-ph]} \BibitemShut
  {NoStop}%
\end{thebibliography}
%

\end{document}